\documentclass[12pt]{article}

\usepackage{fullpage}

\usepackage{algorithm}
\usepackage{algpseudocode}
\algtext*{EndWhile}{}
\algtext*{EndFor}{}
\algtext*{EndIf}{}

 \usepackage{amssymb, amsmath, amsthm}
 
\usepackage{thmtools}
\usepackage{thm-restate}

 \usepackage[colorlinks]{hyperref}
 \usepackage[colorinlistoftodos, prependcaption, textsize=tiny]{todonotes}
\hypersetup{linktoc=all}

\usepackage{xcolor}
\usepackage{graphicx}
\graphicspath{{figs/}}

\allowdisplaybreaks

\usepackage{multicol}
\usepackage{amsmath}

\newsavebox{\leftcaptionbox}
\usepackage{caption}
\DeclareCaptionFont{mymedium}{\fontsize{7.8pt}{9.2pt}\selectfont}

\declaretheorem[name=Theorem,numberwithin=section]{theorem}

\newtheorem{definition}{Definition}[section]
\newtheorem{lemma}{Lemma}[section]

\newcommand{\poly}{\mathrm{poly}}
\newcommand{\opt}{\mathrm{opt}}

\newcommand{\Ids}{I_{\mathsf{ds}}}
\newcommand{\Iex}{I_{\mathsf{ex}}}
\newcommand{\Idn}{I_{\mathsf{dn}}}
\newcommand{\Iac}{I_{\mathsf{ac}}}

\newcommand{\ball}{\mathtt{ball}}

\mathchardef\mhyphen="2D

\AtBeginDocument{}
\AtBeginDocument{}
\AtBeginDocument{}

\counterwithin{figure}{section}
\AtBeginDocument{}

\title{Capacitated Sum of Radii: Improved FPT Approximations and Hardness Bounds}

\date{}
  \author{Han Dai \footnote{The work of HD and SL is supported by State Key Laboratory for Novel Software Technology, and New Cornerstone Science Foundation.} \\School of Computer Science,\\ Nanjing University, \\ Nanjing, Jiangsu Province, China. \\ \href{mailto:handai@smail.nju.edu.cn}{handai@smail.nju.edu.cn}
 \and
Shi Li \footnotemark[\value{footnote}] \\
 School of Computer Science,\\ Nanjing University, \\ Nanjing, Jiangsu Province, China. \\ \href{mailto:shili@nju.edu.cn}{shili@nju.edu.cn}
 }

\begin{document}
     \maketitle
   \begin{abstract}
We study capacitated sum-of-radii clustering in general metric spaces under the supplier
model, where candidate facilities and clients are separate sets.
The goal is to open at most $k$ facility copies and assign every client to an open copy, subject to capacity constraints, while minimizing the sum of their service radii. The service radius of a copy is the maximum distance to a client assigned to it.
Under hard capacities, each facility may be opened at most once; soft capacities allow multiple copies of the same facility.

For uniform hard capacities and every fixed $\epsilon > 0$, we establish the first
$(3-\epsilon)$-inapproximability result for deterministic polynomial-time and
fixed-parameter tractable (FPT) algorithms parameterized by $k$, assuming
$\mathrm{P}\ne\mathrm{NP}$ and $\mathrm{FPT}\ne\mathrm{W[1]}$, respectively.
We also give a randomized FPT $(3+\epsilon)$-approximation.
The same approximation factor was previously known for the co-located model, where the facility and client sets are the same~\cite{FiltserG26, JaiswalKY26}.

For  hard capacities, we give a  deterministic FPT
$(5+\epsilon)$-approximation algorithm, improving upon the previous
approximation factor of
$3+2\sqrt{2}+\epsilon\approx5.83+\epsilon$~\cite{FiltserG26}.
A  deterministic extension achieves the same approximation guarantee in the outlier setting. For  soft capacities without outliers, we give a randomized FPT $(3.795+\epsilon)$-approximation algorithm.
All our algorithms run in $f(k,\epsilon)n^{O(1)}$ time, where $n$ is the
total number of facilities and clients.
\end{abstract}

   \clearpage
   \maketitle
    \tableofcontents
\clearpage
     
\section{Introduction}\label{sec:intro}

We study \emph{capacitated sum-of-radii clustering} in general metric spaces.
An instance consists of candidate facilities $F$, clients $C$, a metric $d$ over $F \cup C$,
a capacity $u_i\in\mathbb Z_{>0}$ for each facility $i\in F$, and a facility
budget $k$. A solution opens at most $k$ facility copies and assigns every
client to an open copy without exceeding its capacity. The radius of a copy
is the maximum distance to a client assigned to it, and the objective is to
minimize the sum of these radii. Under \emph{hard capacities}, each facility
may be opened at most once; under \emph{soft capacities}, multiple copies
may be opened at the same location, each with its own capacity and radius.
Capacities are \emph{uniform} if all $u_i$ are equal. Unless stated otherwise, we allow \emph{general capacities},
which may vary among facilities and include uniform capacities as a special case.
We define $n=|F|+|C|$.

When the desired number of clusters is small relative to the input size,
allowing the running time to depend exponentially on $k$ can make better
approximation guarantees possible while retaining a polynomial dependence
on $n$. This motivates our focus on \emph{fixed-parameter tractable} (FPT)
approximation algorithms. Given a precision parameter $\epsilon>0$, an
FPT $(\alpha+\epsilon)$-approximation algorithm for our problem finds a
feasible solution whose sum-of-radii is at most $(\alpha+\epsilon)$ times
the optimum in time $f(k,\epsilon)\poly(n)$, for a computable function $f$;
the polynomial exponent is independent of both $k$ and $\epsilon$.
For a randomized algorithm, the guarantee holds with at least constant
success probability. All algorithms we develop have this running-time form.

In the \emph{uncapacitated} setting, all facilities have infinite
capacity. The uncapacitated sum-of-radii objective has a long history, including
exact algorithms for a fixed number of clusters in the Euclidean
plane~\cite{CapoyleasRW91}, constant-factor approximations in general
metrics~\cite{CharikarP04,FriggstadJ22}, and a quasi-polynomial-time
approximation scheme~\cite{GibsonKKPV10}. Related work also studies the
sum-of-diameters objective~\cite{DoddiMRTW00,FriggstadJ22}.
For the classical co-located sum-of-radii problem, where $F=C$, Buchem, Ettmayr,
Rosado, and Wiese \cite{BuchemERW24} obtained a polynomial-time
$(3+\epsilon)$-approximation.
In the FPT setting, Chen, Xu, Xu, and Zhang~\cite{ChenXXZ24} gave a randomized
$(2+\epsilon)$-approximation for this problem. Grandoni, Gupta, and
Yadav~\cite{GrandoniGY26} subsequently obtained a deterministic
$(1+\epsilon)$-approximation in time
$(1/\epsilon)^{O((k/\epsilon)\log(1/\epsilon))}n^{\poly(1/\epsilon)}$.
Their running time is FPT in $k$ for each fixed $\epsilon>0$, but its
polynomial exponent depends on $\epsilon$.
Related FPT approximations also handle matroid constraints~\cite{0002V20}.

For capacitated sum-of-radii, Inamdar and Varadarajan~\cite{0002V20}
gave an FPT $28$-approximation for uniform hard capacities.
Bandyapadhyay, Lochet, and Saurabh~\cite{BandyapadhyayL023a} improved this
to $4+\epsilon$ and obtained a $15+\epsilon$ approximation for 
hard capacities. Jaiswal, Kumar, and Yadav~\cite{JaiswalKY26} gave randomized
FPT approximations with factors $3+\epsilon$ and
$4+\sqrt{13}+\epsilon$, respectively. Filtser and Gadekar~\cite{FiltserG26}
obtained a deterministic $(3+2\sqrt{2}+\epsilon)$-approximation  with general capacities and a randomized $(3+\epsilon)$-approximation for
uniform capacities, both in FPT time and extending to monotone symmetric
norms of the radii. They also proved a $(1+1/e-\epsilon)$ NP-hardness bound
for uniform capacities and ruled out such an approximation in
$f(k)n^{o(k)}$ time under Gap-ETH.

The relationship between facilities and clients matters when comparing
these results. Our formulation is the \emph{supplier model}, in which
$F$ and $C$ are specified separately without any containment requirement.
The co-located model $F=C$ is a special case of the
\emph{client-as-facility} model $C\subseteq F$.
For uniform capacities, the distinction matters: previous algorithms use
sampled clients as centers, whereas in the supplier model these clients
may not be eligible facilities. With  general capacities, however,
adding a facility of capacity zero at each location in $C\setminus F$
makes any supplier instance satisfy $C\subseteq F$ without changing its
feasible assignments or optimum. Similarly, assigning capacity zero to
locations in $C\setminus F$ makes the model $F\subseteq C$ equivalent to
$F=C$. Zero-capacity facilities can always be discarded to recover our
positive-capacity input convention. Adding zero capacities does not
preserve uniformity.
Moreover, Filtser and Gadekar~\cite{FiltserG26} explicitly observe that their
 $(3+2\sqrt{2}+\epsilon)$-approximation applies to the supplier
model.

Finally, we also consider the \emph{outlier} variant: given a
budget $z$, a solution may leave at most $z$ clients unassigned, while
respecting the facility budget and capacities for all assigned clients.
Previous work studies outliers together with other clustering
constraints.
Ahmadian and Swamy~\cite{AhmadianS16}
gave approximation algorithms for lower bounds on cluster sizes
with and without outliers, and Buchem, Ettmayr, Rosado, and Wiese ~\cite{BuchemERW24} obtained a $(3+\epsilon)$-approximation for
uncapacitated sum-of-radii with outliers and
a $(3.5+\epsilon)$-approximation under generalized lower bounds.
Liu, Gutin, Xu, and Zhang~\cite{LiuGXZ26} studied group-specific outlier budgets and gave
a $(2+\epsilon)$-approximation parameterized by $k$ and the total outlier
budget. Gadekar~\cite{gadekar2026fpt} obtained a deterministic FPT
$(3+\epsilon)$-approximation for fair sum-of-radii with outliers and general
norm objectives.

\subsection{Our results}

We give  FPT approximation algorithms for  capacitated sum-of-radii in the supplier model, including extensions to
outliers and soft capacities. We also establish $(3-\epsilon)$-inapproximability
bounds for uniform hard capacities.

\begin{theorem}\label{thm:np}
For every fixed $0<\epsilon<2$, there is no deterministic polynomial-time
$(3-\epsilon)$-approximation for uniform hard-capacitated sum-of-radii unless
$\mathrm P=\mathrm {NP}$.
\end{theorem}

\begin{theorem}\label{thm:uniform-hardness}
    For every $0 < \epsilon < 2$, there is no deterministic $(3-\epsilon)$-approximation for uniform hard-capacitated sum-of-radii problem running in time $f(k)n^{O(1)}$ for any computable function $f$, unless $\mathrm{FPT}=\mathrm W[1]$.
\end{theorem}
Theorems~\ref{thm:np} and~\ref{thm:uniform-hardness} rule out approximation
factors below $3$ for deterministic polynomial-time and FPT algorithms
in the supplier model under the respective assumptions. Filtser and Gadekar~\cite{FiltserG26} previously proved a
$(1+1/e-\epsilon)$ lower bound in the co-located setting. Their
polynomial-time and $f(k)n^{o(k)}$-time lower bounds follow from
NP-hardness and Gap-ETH, respectively, through Max $k$-Coverage
reductions~\cite{Feige98,Manurangsi20}. Our parameterized lower bound
excludes deterministic FPT approximations under
$\mathrm{FPT}\ne\mathrm{W[1]}$ in the more general supplier model.

\begin{theorem}\label{thm:hard}
For every $0<\epsilon\leq 1$,  hard-capacitated sum-of-radii admits a
 deterministic $(5+\epsilon)$-approximation in running time $2^{O(k^2\log(k+1)+k\log(2k/\epsilon))}n^{O(1)}.$
\end{theorem}

This improves the approximation factor from $3+2\sqrt{2}+\epsilon$
to $5+\epsilon$ and applies to the supplier model.
Both our algorithm and the previous algorithm of Filtser and Gadekar~\cite{FiltserG26} are deterministic.

\begin{theorem}\label{thm:uniform}
For every $0<\epsilon\leq 1$, uniform hard-capacitated sum-of-radii admits a randomized $(3+\epsilon)$-approximation in running time $2^{O(k^2\log(k+1)+k\log(2k/\epsilon))}n^{O(1)}.$
\end{theorem}

This extends the $(3+\epsilon)$ approximation previously obtained in the
co-located setting~\cite{FiltserG26,JaiswalKY26} to the supplier model.
The leading constant agrees with our lower bound for deterministic FPT
algorithms, although the approximation algorithm is randomized.

\begin{theorem}
\label{thm:hard-outliers}
For every $0<\epsilon\le1$,  hard-capacitated sum-of-radii with outliers admits a deterministic
$(5+\epsilon)$-approximation in running time $2^{O(k^2\log(k+1)+k\log(2k/\epsilon))}n^{O(1)}.$
\end{theorem}

\begin{theorem}\label{thm:soft}
For every $0<\epsilon\leq1$,  soft-capacitated sum-of-radii admits a randomized
$(3.795+\epsilon)$-approximation in running time $2^{O(k^2\log(k+1)+k\log(2k/\epsilon))}n^{O(1)}.$
\end{theorem}

The $(5+\epsilon)$-approximation algorithms for hard capacities
with and without outliers are deterministic. The randomized algorithms
for uniform hard capacities and for soft capacities each achieve
their stated approximation guarantee with probability at least
$1-n^{-2}$. Every returned solution respects the original capacities
and opens at most $k$ facilities, counting copies separately.
In the outlier variant, at most $z$ clients remain unassigned.

\subsection{Our Techniques}
\paragraph{Hardness}
We reduce from Gap-Independent Set on regular graphs. For any fixed
constant $c>1$, the input is a regular graph $G$ and a target $p$, with
the promise that either $\alpha(G)\ge p$ (the YES-case) or
$\alpha(G)<p/c$ (the NO-case), where $\alpha(G)$ is the maximum size
of an independent set in $G$. Distinguishing these cases admits no
deterministic polynomial-time algorithm unless $\mathrm{P}=\mathrm{NP}$,
and no deterministic $f(p)|V(G)|^{O(1)}$-time algorithm for any computable
function $f$ unless $\mathrm{FPT}=\mathrm{W[1]}$
(Theorems~\ref{thm:regular-gap-np} and~\ref{thm:regular-gap-fpt}).

Our reduction uses uniform capacities and only two facility--client
distances, $1$ and $3$. Given such an instance $(G,p)$, we create $p$
groups of vertex facilities and one auxiliary facility, with budget
$k=p+1$. Padding makes the total number of clients exactly $ku$, forcing
every open facility to serve exactly $u$ clients.

Each vertex facility has exactly $u$ clients at distance $1$. It can
therefore use radius $1$ only by serving all of them. Shared padding
clients allow at most one such facility per group, while shared
incident-edge clients force the corresponding vertices to be distinct
and independent. Conversely, an independent set of size $q\le p$ yields
a solution in which $q$ vertex facilities and the auxiliary facility
have radius $1$, and the remaining $p-q$ facilities have radius $3$.
Thus the optimum is
$1+3p-2\min\{p,\alpha(G)\}$.
The YES-case has cost $p+1$, whereas the NO-case has cost greater than
$1+(3-2/c)p$. For sufficiently large $c$ and $p$, the ratio between
these bounds approaches $3$.

\paragraph{Algorithms for Hard Capacitated Setting}
For  hard capacities, our algorithm builds on the dense-ball search and
equal-cardinality exchanges of Filtser and Gadekar~\cite{FiltserG26}.
A candidate facility can either serve its corresponding optimal cluster
directly or serve nearby clients from other clusters. In the latter
case, those clusters receive equally many clients in return, preserving
capacities.

We first fix the candidate facilities and donor sets. At each facility selection, we branch over a shortlist of at most $k$ candidates; one choice preserves every other optimal facility. Removing selected facilities from the candidate pool ensures distinctness. We defer the choice between
direct service and exchange until these choices and their geometric
constraints have been fixed. A single threshold then coordinates the
exchanges. Averaging over the threshold bounds the total radius by
$5\sum_\ell r_\ell$, where $r$ is the rounded optimal radius vector.
Only finitely many threshold values produce distinct exchange patterns,
so we enumerate their breakpoints and test feasibility by integral
maximum flow. Radius rounding gives the $(5+\epsilon)$ factor.
We present the construction using bounded-answer oracle queries and then enumerate their answers. Together with threshold enumeration, this gives a deterministic FPT algorithm.

\paragraph{Extension to outliers}
With outliers, a dense ball may contain clients that the optimum leaves
unassigned. We modify the search and exchange argument to account for
these clients. The analysis tracks both the sizes of exchanged sets and
the number of unserved clients, ensuring that at least $|C|-z$ clients
can be assigned without increasing capacities or opening additional
facilities. A final maximum-flow computation certifies this coverage.
The common-threshold cost analysis remains valid, giving the same
$(5+\epsilon)$ approximation factor.

\paragraph{Uniform capacitated}
Previous uniform-capacity algorithms~\cite{JaiswalKY26,FiltserG26}
distinguish heavy and light optimal clusters and use sampled clients as
centers. In the supplier model, these clients may not be eligible
facilities. We instead use them as representatives: 
For each heavy label $\ell$, we select an unused facility that is safe for $\ell$ and lies within $r_\ell$ of its sampled representative. Its radius-$3r_\ell$ ball covers the optimal cluster on the successful sampling branch. Whenever a pairing is attempted, Algorithm~\ref{alg:Repair-Candidates(SoCG)} constructs at most $k+1$ repair candidates for the current eligible set.

The key structural property comes from a deficient maximum-flow cut.
In a consistent state, the resulting Hall-violating client set avoids
both balls of every completed pair and intersects an unused optimal
cluster. This guides a bounded search that either adds a ball for a new
cluster or pairs it with a singly represented cluster. A pair uses one
base ball to cover both clusters and a repair ball to supply additional
capacity. Each correct rejection eliminates a distinct singly
represented cluster from the local search. The search contains a
consistent completion, unless it returns a feasible solution earlier.
Every state uses at most $k$ distinct facilities and has total radius
at most $3\sum_\ell r_\ell$, yielding the $(3+\epsilon)$ approximation.

\paragraph{Algorithms for Soft Capacitated Setting}
For soft capacities, we obtain two candidate solutions from the same
partially sampled representatives. The first gives a
$(4+\epsilon)$-approximation. Inspired by the temporary overloads used
by Jaiswal, Kumar, and Yadav~\cite{JaiswalKY26}, we allow tentative assignments to
exceed capacities and then repair them. Several overloaded balls can
 share a single repair facility. Assignment and repair failures also guide
the sampling of representatives from undiscovered clusters.
If $I$ indexes represented clusters and $H$ the remaining clusters,
define $B_S=\sum_{\ell\in S}r_\ell$. The expanded balls cost at most
$3B_I+2B_H$,  and the repair facilities cost at most $B_I$, for a total of
$4B_I+2B_H$.

 The second solution retains the facilities for $I$ and applies dense-ball
search and equal-cardinality exchanges to $H$. The representatives
bound the additional radius at each represented donor by twice the
largest radius of a cluster exchanging with it. Applying the common
threshold gives a smaller coefficient on $B_I$ at the expense of a
larger coefficient on $B_H$. Taking the cheaper of the two solutions
yields the $(3.795+\epsilon)$-approximation.

\paragraph{Organization}
Section~\ref{sec:prelim} gives the definitions and tools used throughout
our algorithms. Section~\ref{sec:hardness} proves the hardness results,
using the regular-graph gap statements established in
Appendix~\ref{app:regular-gap}. Section~\ref{sec:hard} presents the
$(5+\epsilon)$-approximation for  hard capacities.
Section~\ref{sec:uniform} gives a $(3+\epsilon)$-approximation algorithm for uniform hard capacities. Section~\ref{sec:nonuniform-soft(SoCG)} presents a $(4+\epsilon)$-approximation for soft capacities, which is further improved to $(3.795+\epsilon)$ in Section~\ref{app:3.795}. Finally, Appendix~\ref{app:outliers} extends our algorithmic framework to instances with outliers.
        
\section{Preliminaries}\label{sec:prelim}

\begin{definition}\label{def:capa-sum-radii}
An instance $\mathcal I=(F,C,d,(u_i)_{i\in F},k)$ of the 
capacitated sum-of-radii problem consists of disjoint finite sets $F$
of candidate facilities and $C$ of clients, a pseudometric $d$ on
$F\uplus C$, capacities $u_i\in\mathbb Z_{>0}$, and an integer budget
$k\ge1$.  Let $n=|F|+|C|$ denote the size of the input.  We say the capacities are uniform if $u_i=u$ for every $i\in F$.

In the hard capacitated setting,  a feasible solution is a set $A\subseteq F$ with
$|A|\le k$ and an assignment $\sigma:C\to A$ satisfying
$|\sigma^{-1}(i)|\le u_i$ for every $i\in A$. The goal of the problem is to minimize its cost, defined as 
$\sum_{i\in A}\max_{j\in\sigma^{-1}(i)}d(i,j),$
where the maximum of an empty set is defined as $0$. 

In the soft capacitated setting, we allow $A$ to be a \emph{multi-set}  of $F$.  We shall use the following equivalent setting: In the input metric, each facility $i$ has $k$ collocated copies in $F$ (including $i$ itself) with the same capacity, and $A$ is restricted to a set as in the hard-capacitated setting.
\end{definition}

Throughout the paper, for every $Z\subseteq F\uplus C, x \in F \uplus C, r \geq 0$, let $\ball_Z(x, r)=\{z\in Z: d(x, z)\leq r\}$. We fix a small enough constant $\epsilon > 0$.

\paragraph{Oracle and Branching Convention}
We describe the pseudocode assuming that all oracle answers are consistent
with a fixed optimal solution. When replacing oracle calls by branching,
discard any branch that encounters an undefined operation, violates a
required condition, or exhausts a bounded search without returning a result.
A failed subroutine discards its calling branch unless an explicit alternative
is specified. Retain only solutions whose assignments satisfy the original
capacity, facility-budget, and coverage requirements, as verified by the
final flow computation. Return the cheapest retained solution, or report
failure if no branch produces one.

\paragraph{Initial Setting by Handling Trivial Cases}
 By making guesses, we can redefine $k$ to be the number of non-empty clusters in the optimal solution, which can only be smaller than the original $k$.  Let  $(r^*_1, \ldots, r^*_k)$, $(i_1^*, \ldots, i^*_k)$ and $(C_1^*, \ldots, C_k^*)$ be the vectors of $k$ radii, open facilities and clusters in the optimal solution respectively. Thus, for every $\ell \in [k]$, we have $\emptyset \neq C_\ell^* \subseteq  \ball_C(i^*_\ell, r^*_\ell)$ and $|C^*_\ell| \leq u_{i^*_\ell}$. Through indexing, we can assume $r^*_1 \leq r^*_2 \leq \cdots \leq r^*_k$. 

Let $\opt = \sum_{i \in [k]} r^*_i$ be the optimal cost, and $\Delta = \max_{i \in [k]} r^*_i$ be the maximum radius in the optimal solution. As there are at most $|F| \cdot |C|$ different values for $\Delta$, we assume $\Delta$ is known by making guesses. We can handle the case $\opt = \Delta = 0$ directly and thus assume $\Delta > 0$ and $\opt > 0$.

\begin{lemma}\label{lem:guess-radii}
In time
$(k/\epsilon)^{O(k)}n^{O(1)}$, one can enumerate radius vectors such that at least one enumerated vector $r=(r_1, \ldots, r_k)$ satisfying
$r_\ell\ge r_\ell^*$ for every $\ell\in [k]$, and
\begin{align*}\label{eq:radii-budget}
 \sum_{\ell=1}^k r_\ell\leq\left(1+\epsilon\right)\opt.
\end{align*}
\end{lemma}
\begin{proof}
We set $h=\frac{\epsilon\Delta}{k}$.
For each candidate set $
 \mathcal{G}=\{0,h,2h,\ldots, \lceil k/\epsilon\rceil h\},$
and enumerate all vectors in $\mathcal{G}^{[k]}$. 
For the correct guess, let 
$r_\ell=h\lceil r^*_\ell/h\rceil$. Then
\begin{align*}
    \sum_\ell r_\ell
 \le\sum_\ell r^*_\ell+kh
 =\opt+{\epsilon\Delta}
 \le\left(1+\epsilon\right)\opt, 
\end{align*} 
where the last inequality holds by $\Delta\leq\opt$. 
$\mathcal G$ contains $
O(k/\epsilon)$ values, so the total enumeration time is $ (k/\varepsilon)^{O(k)}n^{O(1)}.$
\end{proof}

For the correct guessing, we have the vector $(r_1, r_2, \cdots, r_k)$ satisfying the conditions of Lemma~\ref{lem:guess-radii}. When the facilities $i_1, i_2, \cdots, i_k$ are given, checking if there is a valid assignment of clients to the centers satisfying the capacity and radius constraints can be done using a maximum-flow algorithm.  Therefore, our goal is to find the vector $(i_1, i_2, \cdots, i_k)$ of $k$ distinct facilities.

          \section{Polynomial and Parameterized Inapproximability of Uniform Hard Capacitated Sum-of-Radii}\label{sec:hardness}

We reduce from Gap-Independent Set on regular graphs. The common
degree is part of the input and need not be bounded by a constant.

\begin{definition}[Regular Gap-Independent Set]\label{def:gap-clique}
Fix a constant $c>1$. Given a nonempty simple $d$-regular graph
$G=(V,E)$ with $d\ge 1$ and an integer $1\le p\le |V|$, distinguish
\begin{align*}
    \text{YES: }\alpha(G)\ge p,
\qquad
\text{NO: }\alpha(G)<p/c,
\end{align*}
where $\alpha(G)$ is the maximum size of an independent set in $G$.
\end{definition}

\begin{theorem}[Polynomial-time gap hardness]\label{thm:regular-gap-np}
For every fixed $c>1$, Regular Gap-Independent Set is NP-hard under
deterministic polynomial-time reductions. In particular, no deterministic
polynomial-time algorithm distinguishes its two cases unless $P=NP$.
\end{theorem}

\begin{theorem}[Parameterized gap hardness]\label{thm:regular-gap-fpt}
For every fixed $c>1$, Regular Gap-Independent Set is
$\mathrm{W[1]}$-hard parameterized by $p$, under deterministic FPT
reductions. In particular, for any computable function $f$, no
deterministic algorithm with running time $f(p)|V|^{O(1)}$ distinguishes
its two cases unless $\mathrm{FPT}=\mathrm{W[1]}$.
\end{theorem}

Theorems~\ref{thm:regular-gap-np} and~\ref{thm:regular-gap-fpt} follow
from the clique gap hardness results of Zuckerman~\cite{Zuckerman07}
and Lin~\cite{Lin21}, respectively, by a gap-preserving regularization
and complementation. Their proofs are given in
Appendix~\ref{app:regular-gap}.

Stronger gaps are known, but the distinction between general and regular
graphs matters. For general graphs, Zuckerman~\cite{Zuckerman07} gives
NP-hardness for a gap of $n^{1-\delta}$ for every fixed $0<\delta<1$.
For regular graphs, the clique hardness of Brandes, Holm, and
Karrenbauer~\cite{BrandesHK16}, followed by complementation, gives
NP-hardness for a gap of $n^{1/2-\delta}$ for every fixed
$0<\delta<1/2$, where $n$ is the number of vertices.
On the parameterized side, Karthik C.~S. and Khot~\cite{KarthikK22}
prove $\mathrm{W[1]}$-hardness for distinguishing a clique of size $p$
from graphs with clique number less than $p/p^{1/H(p)}$, for any
unbounded nondecreasing computable function $H:\mathbb N\to\mathbb N$
with $H(p)\le p$. This stronger result uses randomized reductions.
Complementation gives the same gap for general Independent Set;
the regularization in Appendix~\ref{app:regular-gap} preserves the
ratio while multiplying the threshold by three. Our reduction needs
only the arbitrary constant gaps under deterministic reductions stated
in Theorems~\ref{thm:regular-gap-np} and~\ref{thm:regular-gap-fpt}.

\paragraph{Reduction from Regular Independent Set to Uniform Capacitated Sum-of-Radii}
Let $(G,p)$ be a Regular Gap-Independent Set instance, with $G=(V,E)$ $d$-regular. For every $v \in V$, let $\delta_v$ be the set of incident edges of $v$. 

We construct the uniform capacitated sum-of-radii instance $\mathcal{I}_{G, p}$ as follows. We set the facility budget to $k=p+1$ and the uniform capacity to $u={|E|}+d$.
Every edge in $E$ is a client. Additionally, we create a block $Q_\ell$ of ${|E|}$ clients
for each $\ell\in[p]$, and a block $R$ of $(p+1)d$ clients. Therefore, the number of clients we created is
\begin{align*}
	|E| + p |E| + (p+1) d = (p + 1) (|E| + d) = ku.
\end{align*}
Consequently, every feasible solution opens exactly $k$ facilities, each serving exactly $u$ clients.

For every $\ell\in[p]$, $v\in V$, we create a facility $i_{\ell, v}$. We also create an auxiliary facility ${i^*}$. As we described, every facility has capacity $u$. Define the facility--client distances by
\begin{align*}
    \operatorname{dist}(i_{\ell, v},j)=
\begin{cases}
1,&j\in Q_\ell\uplus \delta_v,\\
3,&\text{otherwise},
\end{cases}
\qquad
\operatorname{dist}({i^*},j)=
\begin{cases}
1,&j\in E \cup R,\\
3,&\text{otherwise}.
\end{cases}
\end{align*}
The distance between distinct facilities, and between distinct clients,
is $2$. These distances form a metric: a triangle with two points on
one side has side lengths $2$ and two elements of $\{1,3\}$, which
satisfy the triangle inequality; all other nondegenerate triangles
have all sides equal to $2$.

\begin{figure}[h]
\centering
\includegraphics[width=\textwidth]{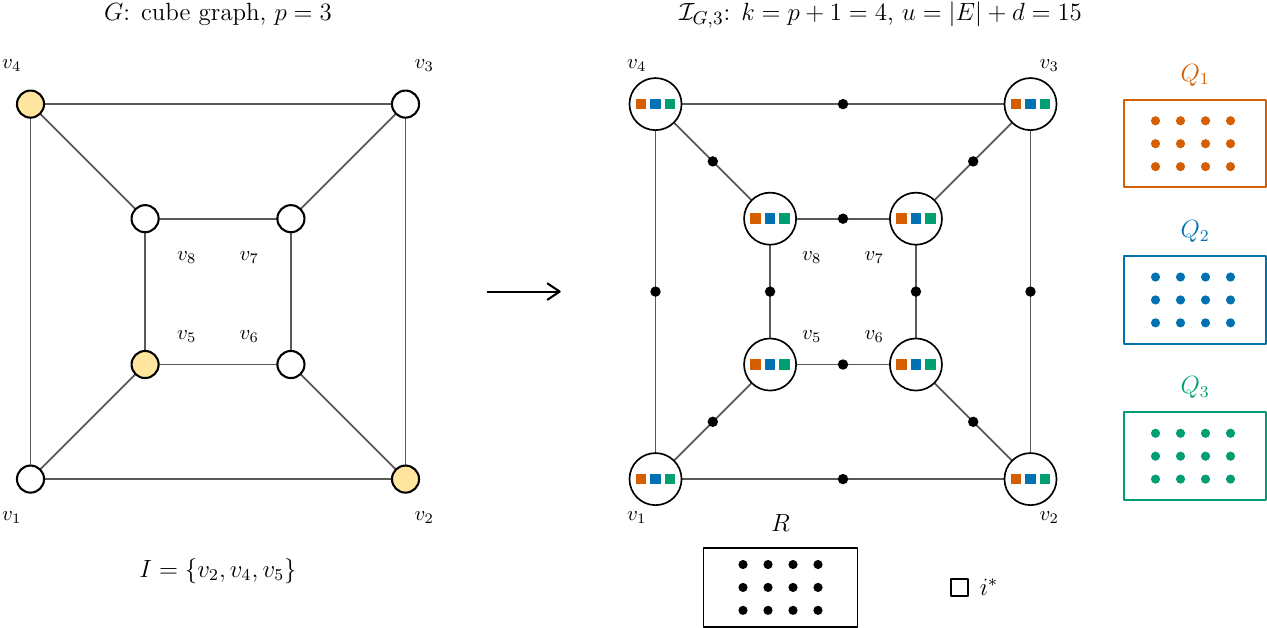}
\caption{The reduction for cube graph $G = (V, E)$ and $p=3$. Left: the 
cube graph, with an independent set $\{v_2,v_4,v_5\}$ highlighted.
Right: the uniform capacitated sum-of-radii instance, with $u = |E| +d = 15$ and $k = p + 1 = 4$. Clients are represented by small solid circles. Every edge is a client. We have $p = 3$ blocks $Q_1, Q_2$ and $Q_3$ of size $|E|=12$ each, and a block $R$ of size $(p+1)d = 12$. 
Facilities are represented by squares.  Each vertex corresponds to $p = 3$ facilities, and we have an auxiliary facility $i^*$. A client and a facility have distance 1 if they are of the same color, or if they are connected by an edge on the right side. Otherwise, they have distance 3.
}
\label{fig:construction}
\end{figure}

Figure~\ref{fig:construction} illustrates the construction for the cube graph with $p=3$.

\begin{lemma}\label{lem:two-capacity}
The constructed instance $\mathcal I_{G,p}$ satisfies $\opt(\mathcal I_{G,p})=1+3p-2\min\{p,\alpha(G)\}.$
\end{lemma}
\begin{proof}
We first prove the upper bound. Suppose that $G$ has an independent
set $\{v_1,\ldots,v_q\}$ of size $q$, where $0\le q\le p$.
For every $\ell\in[q]$, open $i_{\ell, v_\ell}$ with radius $1$
and assign $Q_\ell\uplus\delta_{v_\ell}$ to it. These sets are
pairwise disjoint, since the vertices form an independent set, and
each contains exactly $|E|+d=u$ clients.
The number of unassigned clients in $E\uplus R$ is
\begin{align*}
    |E|+(p+1)d-qd=u+(p-q)d\ge u.
\end{align*}
Open $i^*$ with radius $1$ and assign any $u$ of these clients to it.
Exactly $(p-q)u$ clients remain. For each $\ell=q+1, \ldots, p$,
open an arbitrary facility $i_{\ell, v}$ with radius $3$; partition
the remaining clients into $p-q$ sets of size $u$ and assign one set
to each of these facilities. Every facility--client distance is at
most $3$, so these assignments are feasible. If $q=p$, no clients
remain and no further facilities are needed. All opened facilities
are distinct, and the total cost is at most $(q+1)+3(p-q)=1+3p-2q.$
In particular, taking $q=\min\{p, \alpha(G)\}$ proves the desired
upper bound on $\opt(\mathcal I_{G, p})$.

For the lower bound, consider any feasible solution. Since there
are $ku$ clients, it opens exactly $k$ facilities, each serving
exactly $u$ clients. Shrink each radius to the maximum distance to
an assigned client; this cannot increase the cost and makes every
radius either $1$ or $3$. A radius-$1$ facility $i_{\ell, v}$ must
serve all of $Q_\ell\uplus\delta_v$, since these are exactly its
$u$ clients at distance $1$. Thus radius-$1$ ordinary facilities
have distinct group indices $\ell$ and pairwise disjoint
incident-edge sets. Since $d\ge1$, they also correspond to distinct
vertices, and these vertices form an independent set. Hence there
are at most $\min\{p,\alpha(G)\}$ such facilities, and at most one
additional radius-$1$ facility, namely $i^*$. Every feasible solution
therefore costs at least
\begin{align*}
    3k-2\bigl(\min\{p,\alpha(G)\}+1\bigr)
=1+3p-2\min\{p,\alpha(G)\}.
\end{align*}
Together with the upper bound, this proves the lemma.
\end{proof}

\paragraph{Hardness consequences}
Fix $0<\epsilon<2$ and apply the construction with $c=8/\epsilon$.
In the YES-case the optimum is $p+1=k$. In the NO-case,
$1\le\alpha(G)<\epsilon p/8$ implies $p>8/\epsilon$, and the lemma gives
\begin{align*}
\opt(\mathcal I_{G,p})>1+(3-\epsilon/4)p, ~\text{and}~
1+(3-\epsilon/4)p-(3-\epsilon)(p+1)
=3\epsilon p/4-2+\epsilon>0.
\end{align*}
Thus the NO-case has optimum greater than $(3-\epsilon)k$.
A deterministic $(3-\epsilon)$-approximation distinguishes the two
cases by testing whether its output cost is at most $(3-\epsilon)k$.
The construction is polynomial-time and its output parameter is
$k=p+1$. Therefore Theorem~\ref{thm:regular-gap-np} proves
Theorem~\ref{thm:np}, and Theorem~\ref{thm:regular-gap-fpt} proves
Theorem~\ref{thm:uniform-hardness}.

\section{A \texorpdfstring{$(5+\epsilon)$}{(5+epsilon)}-Approximation for Hard Capacities}\label{sec:hard}

For simplicity, we prove Theorem~\ref{thm:hard} by first describing an algorithm with
oracle access to the fixed optimal solution. In Appendix~\ref{app:hard-oracle}, we eliminate the oracle by branching over its possible answers and prove the running-time bound in Theorem~\ref{thm:hard}.
The optimal clusters specify the oracle and serve as witnesses in the
proof. Fix a total ordering of $F$ and use it to break ties in every
oracle query selecting a facility. 
\begin{figure}[p]
\begin{minipage}{\linewidth}
\small
\begin{algorithm}[H]
\caption{\textsc{Construct-Hard-Solution}}\label{alg:hard-oracle}\label{alg:classify-active-index}
\begin{algorithmic}[1]

\Require Instance $(F,C,d,(u_i)_{i\in F},k)$, precision $\epsilon$, access to the oracle
\State Run the initialization procedure in Section~\ref{sec:prelim}
\State $\Iac\gets[k]$; $\Ids,\Iex,\Idn\gets\emptyset$; $Q\gets C$; $U\gets F$
\While{$\Iac\ne\emptyset$}
  ~Choose $\ell\in\Iac$ of minimum $r_\ell$
  \State $(i_\ell,D_\ell,a_\ell)\gets\Call{Find-Dense-Ball}{\ell,Q,U}$
  \State $U\gets U\setminus\{i_\ell\}$; $\Iac\gets\Iac\setminus\{\ell\}$
  \If{$a_\ell\le r_\ell$}\label{algstep:direct-service}
    ~$\Ids\gets\Ids\cup\{\ell\}$
  \Else
    ~Query the oracle for $N_\ell=\{t:D_\ell\cap C_t^*\ne\emptyset\}$

    \State $\Iex\gets\Iex\cup\{\ell\}$; $\Idn\gets\Idn\cup N_\ell$
    \State $\Iac\gets\Iac\setminus N_\ell$; $Q\gets Q\setminus D_\ell$\label{algstep:Fac-Q}
  \EndIf
\EndWhile
\State $(i_t,\Gamma_t,b_t)_{t\in\Idn}\gets\Call{Select-Donor-Facilities}{U}$
\State Form $\Theta$ as in~\eqref{eq:hard-threshold-set}; initialize $\mathcal S\gets\emptyset$
\For{each $\theta\in\Theta$}
  ~ Compute $(R_h(\theta))_{h\in[k]}$ using~\eqref{eq:hard-output-radii}
  \State Use maximum flow to check if there is a valid assignment with facility vector $(i_h)_{h \in [k]}$ and radius vector $(R_h(\theta))_{h \in [k]}$
  \If{yes}
     Add the resulting solution to $\mathcal S$
  \EndIf
\EndFor
\State \Return a minimum-cost solution in $\mathcal S$
\end{algorithmic}
\end{algorithm}

\begin{algorithm}[H]
	\caption{\textsc{Find-Dense-Ball}($\ell,Q,U$)}\label{alg:find-candidate-dense-ball}
	\begin{algorithmic}[1]
		
		\State $Q'\gets Q$
		\For{$v=1,\ldots,k$}
		\State $s(i)\gets\min\{u_i,|\ball_C(i,r_\ell)\cap Q'|\}$ for each $i\in U$
		\State Query the oracle for a facility $y\in U$ \emph{safe} for $\ell$ maximizing $s(y)$, as defined in text

		\State $D\gets\ball_C(y,r_\ell)\cap Q'$

		\State Query the oracle for $a =\min\{r_h: h\in [k], D\cap C_h^*\ne\emptyset\}$ \label{algstpe:anchor-query}
		\State Query the oracle whether $C_\ell^*\subseteq\ball_C(y,3r_\ell+2a)$
        \If{yes}~ $i_\ell\gets y$, $D_\ell\gets D$, $a_\ell\gets a$; \Return $(i_\ell,D_\ell,a_\ell)$
\EndIf
		\State $Q'\gets Q'\setminus\ball_C(y,r_\ell+2a)$
		\EndFor

	\end{algorithmic}
\end{algorithm}

\begin{algorithm}[H]
	\caption{\textsc{Select-Donor-Facilities}($U$)}\label{alg:select-donor}
	\begin{algorithmic}[1]
		
		\For{each $t\in\Idn$}
		\State $\Gamma_t\gets\{\ell\in\Iex:t\in N_\ell\}$; $b_t\gets\min_{\ell\in\Gamma_t}r_\ell$
		\State $V_t\gets U\cap\displaystyle\bigcap_{\ell\in\Gamma_t}\ball_F(i_\ell,r_\ell+r_t)$
		\State Query the oracle for a facility $i_t\in V_t$ safe for $t$ of maximum capacity

		\State $U\gets U\setminus\{i_t\}$
		\EndFor
		\State \Return $(i_t,\Gamma_t,b_t)_{t\in\Idn}$
	\end{algorithmic}
\end{algorithm}

\end{minipage}
\end{figure}

The main procedure \textsc{Construct-Hard-Solution} (Algorithm~\ref{alg:classify-active-index}) builds a complete solution by calling \textsc{Find-Dense-Ball} (Algorithm~\ref{alg:find-candidate-dense-ball}) and \textsc{Select-Donor-Facilities} (Algorithm~\ref{alg:select-donor}).

\subsection{Finding a Dense Ball}\label{sec:hard-dense}

We first analyze the procedure \textsc{Find-Dense-Ball}. The procedure takes a label $\ell \in [k]$, sets $Q \subseteq C$ and  $U \subseteq F$.  For a label $\ell\in[k]$, call a facility \emph{safe for $\ell$} if it differs from every $i_h^*$ with $h\ne\ell$. We guarantee that $C_\ell^* \subseteq Q$ and $i^*_\ell \in U$ when all the oracle requests are correctly answered.

\begin{lemma}\label{lem:alg-1-property}
	Suppose $C_\ell^*\subseteq Q$ and $i_\ell^*\in U$.
	Algorithm~\ref{alg:find-candidate-dense-ball}, with oracle answers,
	returns $\Big(i_\ell \in U,D_\ell \subseteq Q\cap \ball_C(i_\ell, r_\ell),a_\ell=\min\{r_h:h \in [k], D_\ell\cap C_h^*\ne\emptyset\}\Big)$ within $k$ trials, where
	\[
	u_{i_\ell}\ge |C_\ell^*|,\qquad |D_\ell|\ge |C_\ell^*|,
	\qquad C_\ell^*\subseteq\ball_C(i_\ell,3r_\ell+2a_\ell).
	\]
	The facility $i_\ell$ is safe for $\ell$.
\end{lemma}
\begin{proof}
We say an iteration of the for loop is accepted if it returns a triple,
and rejected otherwise. At the start of each trial, suppose
$C_\ell^*\subseteq Q'$. Since $i_\ell^*\in U$ is safe for $\ell$,
its score is at least $|C_\ell^*|$. The maximum-score choice therefore
satisfies $\min\{u_y,|D|\}\ge |C_\ell^*|>0$. Thus $D$ is nonempty
and the anchor radius is well-defined. Choose any label $h$ attaining
$a$ and call it the \emph{anchor}. 
	
	Focus on some rejected iteration. If $C_\ell^* \cap \ball_C(y,r_\ell+2a) \neq \emptyset$, then the diameter bound on $C_\ell^*$ gives $C_\ell^* \subseteq \ball_C(y, 3 r_\ell+2a)$, contradicting rejection.  Thus, we have $C_\ell^* \cap \ball_C(y,r_\ell+2a) = \emptyset$, and thus the deletion preserves $C_\ell^* \subseteq Q'$. 
	
	Initially $C_\ell^*\subseteq Q'=Q$, and the preceding argument
shows that every rejected trial preserves this inclusion. Hence the
score bound holds in every trial. In an accepted trial, this bound
and the acceptance condition establish all the claimed properties
of the returned triple.
	
	It remains to show that some iteration will be accepted.  Consider the anchor $h$ of a rejected iteration. $D\cap C_h^* \neq \emptyset$ implies that $C_h^* \subseteq \ball_C(y, r_\ell + 2a)$. So the deletion removes all remaining clients of $C_h^*$ from $Q'$. This anchor has $h\ne\ell$ and cannot occur again. So there are at most $k-1$ rejected iterations.
\end{proof}

\begin{figure}[h]
	\centering
	\includegraphics[width=0.85\textwidth,height=5.5cm,keepaspectratio]{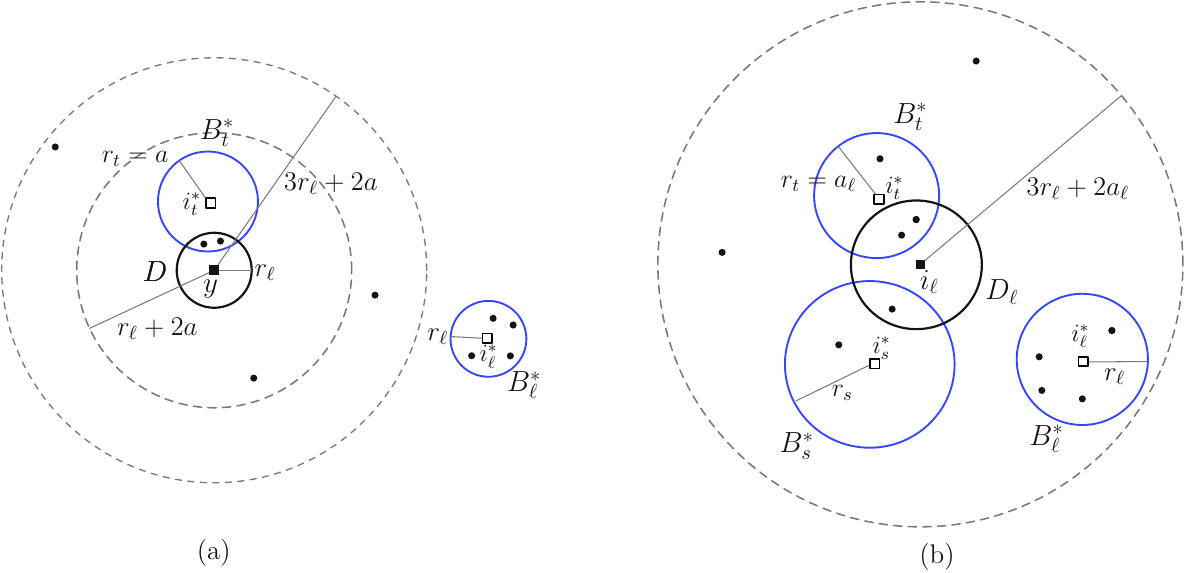}
	\caption{Dense-ball search. Blue balls represent optimal covering balls;
		black balls represent candidate dense balls. Filled squares are selected
		facilities, hollow squares are optimal facilities, and dots are clients.
		(a) The oracle rejects $D$: the ball of radius $r_\ell+2a$ can be deleted
		from $Q'$ while preserving $C_\ell^*$ and removing the anchor cluster.
		(b) The oracle accepts $D_\ell$: facility $i_\ell$ covers $C_\ell^*$
		within radius $3r_\ell+2a_\ell$.}
	\label{fig:hard-figure-1}
\end{figure}

Figure~\ref{fig:hard-figure-1} illustrates the two outcomes of an iteration of Algorithm~\ref{alg:find-candidate-dense-ball}.

\subsection{The Main Procedure}\label{sec:hard-main}
Then we discuss the main procedure described in Algorithm~\ref{alg:hard-oracle}. The facility labels in $\Ids, \Iex, \Idn$ and $\Iac$ are called \emph{direct-service}, \emph{exchangeable}, \emph{donor}, and
\emph{active} facility labels, respectively. The names will be clear as we describe the algorithm.

\begin{lemma}\label{lem:hard-loop-invariants}
At the end of each iteration
of the while loop in Algorithm~\ref{alg:hard-oracle}, the following
invariants hold:
\begin{enumerate}
\item $[k]=\Ids\uplus\Iex\uplus\Idn\uplus\Iac$.
\item $Q=C\setminus\bigcup_{\ell\in\Iex}D_\ell$, the sets
$(D_\ell)_{\ell\in\Iex}$ are pairwise disjoint, and
$C_h^*\subseteq Q$ for every $h\in\Iac$.
\item The selected facilities $(i_\ell)_{\ell\in\Ids\cup\Iex}$ are
pairwise distinct and safe for their labels,
$U=F\setminus\{i_\ell:\ell\in\Ids\cup\Iex\}$, and
$i_h^*\in U$ for every $h\in\Iac\cup\Idn$.
\item For every $\ell\in\Iex$, $\emptyset\ne N_\ell\subseteq\Idn$
and $r_t\ge a_\ell>r_\ell$ for every $t\in N_\ell$.
\end{enumerate}
\end{lemma}
\begin{proof}
All four properties hold before the first iteration. Assume they hold
before an iteration processing label $\ell$. Then $C_\ell^*\subseteq Q$
and $i_\ell^*\in U$, so Lemma~\ref{lem:alg-1-property} applies.
It returns a facility $i_\ell\in U$ safe for $\ell$ and a nonempty
set $D_\ell\subseteq Q$. Removing $i_\ell$ from $U$ preserves
property~3: it is distinct from earlier selections and differs from
$i_h^*$ for every other still active or donor label $h$.

If $a_\ell\le r_\ell$, the algorithm moves $\ell$ from $\Iac$ to
$\Ids$ without changing $Q$ or any donor set, preserving the other
properties. Otherwise, every $t\in N_\ell$ satisfies
$r_t\ge a_\ell>r_\ell$. The radii of processed labels are
nondecreasing, since each iteration selects a minimum-radius active
label and no label becomes active again. Thus no label already in
$\Ids\cup\Iex$, nor $\ell$ itself, belongs to $N_\ell$.
Consequently, $N_\ell\subseteq\Iac\cup\Idn$ before the update.
Moving its active labels to $\Idn$ and moving $\ell$ to $\Iex$
preserves the partition and establishes property~4.

Finally, $D_\ell\subseteq Q$ makes it disjoint from all previously
removed dense sets. Every active cluster meeting $D_\ell$ has its
label in $N_\ell$ and becomes a donor, so deleting $D_\ell$ preserves
$C_h^*\subseteq Q$ for every remaining active label. This proves
property~2 and completes the induction.
\end{proof}

In particular, each call to \textsc{Find-Dense-Ball} satisfies the
hypotheses of Lemma~\ref{lem:alg-1-property}. At termination,
\begin{equation}\label{eq:hard-classification}
 [k]=\Ids\uplus\Iex\uplus\Idn,
 \qquad N_\ell\subseteq\Idn\quad(\ell\in\Iex),\qquad
 (D_\ell)_{\ell\in\Iex}\text{ are pairwise disjoint}.
\end{equation}

\paragraph{Completing the solution with a common threshold}
For each donor $t\in\Idn$, let
$\Gamma_t=\{\ell\in\Iex:t\in N_\ell\}$ and
$b_t=\min_{\ell\in\Gamma_t}r_\ell$.
The set $\Gamma_t$ is nonempty. The donor-selection subroutine,
described in Section~\ref{sec:hard-donors}, returns a facility $i_t$
with enough capacity and with
$d(i_t,i_\ell)\le r_t+r_\ell$ for every $\ell\in\Gamma_t$.
All locations are fixed before any exchanges are chosen.

For a common threshold $\theta\in[0,1]$, define
\[
 E(\theta)=\{\ell\in\Iex:\theta>r_\ell/a_\ell\},
 \qquad
 q_t(\theta)=\max\bigl(\{r_\ell:\ell\in E(\theta)\cap\Gamma_t\}\cup\{0\}\bigr).
\]
Facilities in $E(\theta)$ exchange clients with their donors; the
other facilities in $\Iex$ use direct service. Assign the following
allowed radii to the selected facilities:
\begin{equation}\label{eq:hard-output-radii}
 R_h(\theta)=
 \begin{cases}
   5r_h, & h\in\Ids,\\
   3r_h+2a_h, & h\in\Iex\setminus E(\theta),\\
   r_h, & h\in E(\theta),\\
   3r_h+\max\{2b_h,4q_h(\theta)\}, & h\in\Idn.
 \end{cases}
\end{equation}
Only the exchange set affects these radii. The main procedure tests
\begin{equation}\label{eq:hard-threshold-set}
 \Theta=
 \begin{cases}
 \{r_\ell/a_\ell:\ell\in\Iex\}\cup\{1\}, & \Iex\ne\emptyset,\\
 \{0\}, & \Iex=\emptyset.
 \end{cases}
\end{equation}
These at most $k+1$ thresholds realize every exchange set, as shown in
Section~\ref{sec:hard-threshold}. Lemma~\ref{lem:output-radii} proves
that the allowed radii admit a feasible assignment on the oracle
execution. We next analyze the donor-selection subroutine.

\subsection{Selecting Donor Facilities}\label{sec:hard-donors}

For each donor $t\in\Idn$, recall the set
$\Gamma_t=\{\ell\in\Iex:t\in N_\ell\}$ and the value
$b_t=\min_{\ell\in\Gamma_t}r_\ell$ from Section~\ref{sec:hard-main}.
The oracle selects an unused facility that is safe for $t$, satisfies
all the corresponding geometric constraints, and has maximum capacity
among such facilities. Algorithm~\ref{alg:select-donor} implements this step.

For $\ell\in\Gamma_t$, a client $x\in D_\ell\cap C_t^*$ witnesses
$d(i_\ell,i_t^*)\le d(i_\ell,x)+d(x,i_t^*)\le r_\ell+r_t.$
At the start of donor selection, Lemma~\ref{lem:hard-loop-invariants}
ensures that $i_t^*\in U$ for every donor $t$. Each earlier donor
selection is safe for its own label and therefore cannot remove
$i_t^*$ for an unprocessed donor $t$. Thus $i_t^*$ remains in $U$
when $t$ is processed and belongs to $V_t$.
Since $i_t^*$ is safe for $t$, the oracle's maximum-capacity choice ensures
$u_{i_t}\ge u_{i_t^*}\ge |C_t^*|$. All selected facilities are distinct,
and their locations are fixed before we choose which exchanges to make.

\paragraph{Feasibility of the completed solution}
\begin{lemma}\label{lem:output-radii}
With oracle answers, for every $\theta\in[0,1]$ the selected facilities
admit a feasible assignment with service radii at most
$(R_h(\theta))_{h\in[k]}$.
\end{lemma}
\begin{proof}
We construct an assignment as a witness. Each $h\in\Ids\cup(\Iex\setminus
E(\theta))$ serves $C_h^*$. Its capacity and radius suffice by
Lemma~\ref{lem:alg-1-property} and~\eqref{eq:hard-output-radii}.

For each $\ell\in E(\theta)$, choose a subset
$Q_\ell\subseteq D_\ell$ of size $|C_\ell^*|$; this is possible by
Lemma~\ref{lem:alg-1-property}. Partition it into
$Q_{\ell,t}=Q_\ell\cap C_t^*$ for $t\in N_\ell$, and partition
$C_\ell^*$ into sets $P_{\ell,t}$ with
$|P_{\ell,t}|=|Q_{\ell,t}|$. Assign $Q_\ell$ to $i_\ell$ and
$P_{\ell,t}$ to $i_t$. The radius $r_\ell$ and capacity of $i_\ell$
suffice. Donor $t$ now serves
\[
 C_t=\left(C_t^*\setminus
       \bigcup_{\ell\in E(\theta)\cap\Gamma_t}Q_{\ell,t}\right)
       \cup\bigcup_{\ell\in E(\theta)\cap\Gamma_t}P_{\ell,t}.
\]
By~\eqref{eq:hard-classification}, the sets $Q_\ell$ are disjoint and
contain only donor clients. Thus these exchanges define a partition of
all clients and preserve the load of every donor:
$|C_t|=|C_t^*|\le u_{i_t}$.

To bound the donor radius, choose $\ell_0\in\Gamma_t$ with
$r_{\ell_0}=b_t$ and $x\in D_{\ell_0}\cap C_t^*$. Every retained
client $j\in C_t^*$ satisfies
\begin{align*}
 d(i_t,j)
 &\le d(i_t,i_{\ell_0})+d(i_{\ell_0},x)+d(x,j)\le(r_t+b_t)+b_t+2r_t=3r_t+2b_t.
\end{align*}
For a received client $j\in P_{\ell,t}$, acceptance of the dense ball
gives $d(i_\ell,j)\le3r_\ell+2a_\ell$. Since $a_\ell\le r_t$,
\[
 d(i_t,j)\le(r_t+r_\ell)+(3r_\ell+2a_\ell)
 \le3r_t+4r_\ell\le3r_t+4q_t(\theta).
\]
Both types of clients lie within the allowed donor radius. Finally, the algorithm selects $k$ distinct facilities.
\end{proof}

\begin{figure}[h]
\centering
\includegraphics[width=0.85\textwidth,height=5.5cm,keepaspectratio]{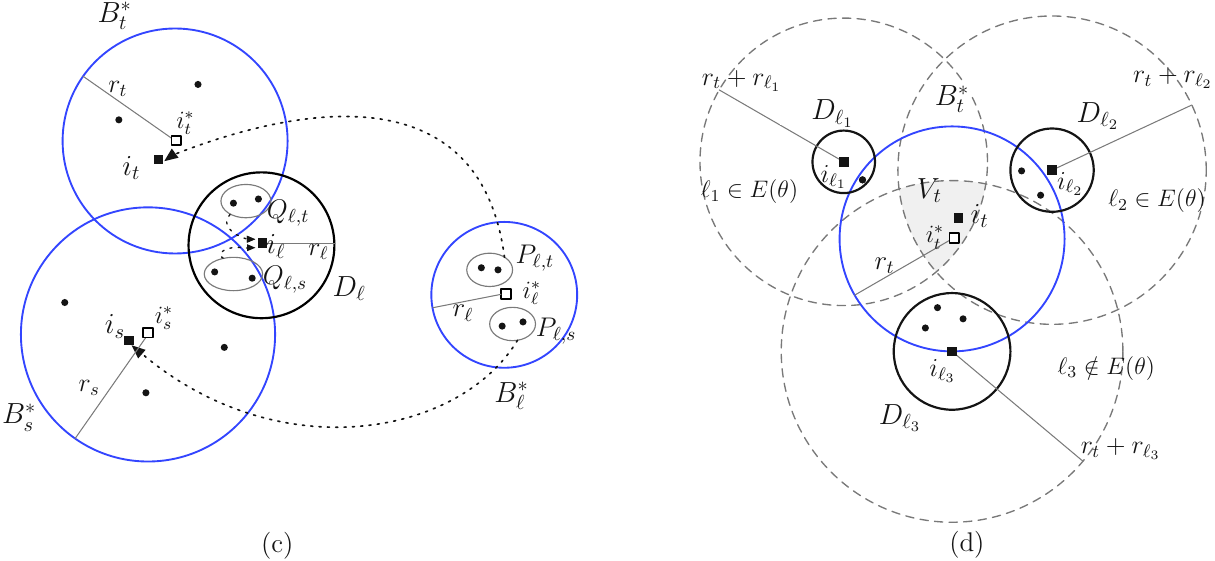}
\caption{Equal-cardinality exchanges and a shared donor.
(c) Facility $i_\ell$ serves $Q_\ell\subseteq D_\ell$ instead of
$C_\ell^*$, with donor set $N_\ell=\{s,t\}$. For each donor
$h\in N_\ell$, it receives $Q_{\ell,h}\subseteq C_h^*$ and sends back
$P_{\ell,h}\subseteq C_\ell^*$
of the same size.
(d) A donor can participate in several exchanges. Its facility is
selected to satisfy $d(i_t,i_\ell)\le r_t+r_\ell$ for every
$\ell\in\Gamma_t$. The common threshold determines which exchanges
occur; here $\ell_1$ and $\ell_2$ exchange and $\ell_3$ uses direct service.}
\label{fig:hard-figure-2}
\end{figure}

The sets $C_h^*$, $Q_{\ell,t}$, and $P_{\ell,t}$ in this proof are
feasibility witnesses; the algorithm does not query them. The
maximum-flow computation finds an integral assignment directly from
the selected facilities, their capacities, and the allowed radii.
Figure~\ref{fig:hard-figure-2} illustrates the exchanges.

\subsection{Approximation Guarantee and the Branching Tree}\label{sec:hard-threshold}

For the cost analysis only, consider a uniformly distributed threshold
$\theta\in[0,1]$. The algorithm itself enumerates $\Theta$.

\begin{lemma}\label{lem:threshold}
With oracle answers,
$\mathbb E_\theta[\sum_{h=1}^k R_h(\theta)]\le5\sum_{h=1}^k r_h$.
\end{lemma}
\begin{proof}
For $h\in\Ids$, the radius is $5r_h$. For $\ell\in\Iex$, we have
$0\le r_\ell<a_\ell$, so
\begin{align*}
 \mathbb E_\theta[R_\ell(\theta)]
 &=\frac{r_\ell}{a_\ell}(3r_\ell+2a_\ell)
   +\left(1-\frac{r_\ell}{a_\ell}\right)r_\ell=3r_\ell+\frac{2r_\ell^2}{a_\ell}\le5r_\ell.
\end{align*}

Fix a donor $t$, and write $r=r_t$ and $b=b_t$. Every
$\ell\in\Gamma_t$ satisfies $r_\ell<a_\ell\le r$, so $r>0$ and
$0\le b<r$. If $\ell$ exchanges with $t$, then
$\theta>r_\ell/a_\ell\ge r_\ell/r$; consequently
$q_t(\theta)\le\theta r$. When $0\le\theta\le b/r$, no such
exchange occurs, and $R_t(\theta)=3r+2b$. When $\theta>b/r$, we have
$R_t(\theta)\le3r+4\theta r$. It follows that
\begin{align*}
 \mathbb E_\theta[R_t(\theta)]
 &\le\int_0^{b/r}(3r+2b)\,d\theta
       +\int_{b/r}^1(3r+4\theta r)\,d\theta
 =3r+\frac{2b^2}{r}+2r\left(1-\frac{b^2}{r^2}\right)=5r.
\end{align*}
Summing over $\Ids\uplus\Iex\uplus\Idn=[k]$ proves the claim.
\end{proof}

To see that the enumerated thresholds attain this average bound, let
$\beta_1<\cdots<\beta_s$ be the distinct ratios
$r_\ell/a_\ell$ for $\ell\in\Iex$, and put $\beta_{s+1}=1$.
The exchange set is empty on $[0,\beta_1]$ and is constant on every
interval $(\beta_j,\beta_{j+1}]$. Thus the thresholds in $\Theta$
realize every exchange set, including the endpoints because the
exchange condition is strict. All radii depend only on that set, so
\[
 \min_{\vartheta\in\Theta}\sum_{h=1}^k R_h(\vartheta)
 \le\mathbb E_\theta\left[\sum_{h=1}^k R_h(\theta)\right]
 \le5\sum_{h=1}^k r_h\le(5+5\epsilon)\opt.
\]
The same conclusion holds when $\Iex=\emptyset$ and $\Theta=\{0\}$.
Lemma~\ref{lem:output-radii} ensures that maximum flow succeeds for
each threshold on the oracle execution. The returned solution
therefore has cost at most $(5+5\epsilon)\opt$.

\paragraph{Eliminating the oracle}\label{app:hard-oracle}
For each label count considered in Section~\ref{sec:prelim}, enumerate
the radius vectors using Lemma~\ref{lem:guess-radii}, ordering their
coordinates nondecreasingly. For each vector, replace the remaining
oracle queries by branching over their explicit answer sets.
For an oracle query selecting a highest-score safe facility in $V$,
order its candidates by nonincreasing score, using the fixed ordering
to break ties. At most $k-1$ facilities
are unsafe for the queried label. Hence, whenever a safe facility exists,
the first safe facility in this order lies among the first
$\min\{k,|V|\}$ facilities. It is exactly the maximum-score safe
facility returned by the oracle. We can therefore simulate this query
by branching over these at most $k$ candidates. If no safe facility
exists, the oracle execution fails, so omitting that failure answer
does not discard a successful oracle execution.

After the preliminary enumeration, the oracle queries are bounded as follows.
\begin{itemize}
\item Each dense-ball trial queries a facility  (at most $k$
answers), an anchor radius from $\{r_h:h\in[k]\}$(at most $k$ answers), and an acceptance bit.
There are at most $k$ searches with at most $k$
trials each,  giving a factor of at most $(2k^2)^{k^2}$.
\item Each donor-set query has at most $2^k$ answers, and there are at
most $k$ such queries, for a factor of at most $2^{k^2}$.
\item Selecting the donor facilities makes at most $k$ further
queries, each with at most $k$ answers, for a factor of
at most $k^k$.
\end{itemize}
The branching algorithm need not determine which of the candidate
facilities are safe. Similarly, we
branch over all anchor radii, acceptance bits, and donor sets, and
apply the oracle and branching convention of Section~\ref{sec:prelim}. The branch matching
the fixed optimum is present. Every other branch also terminates:
the dense-ball searches retain their $k$-trial cap, and every
iteration of the main loop removes an active label. Maximum flow verifies
every returned assignment, so even branches with inconsistent answers
can contribute only feasible solutions. We return the cheapest
feasible solution over all branches.

For a fixed enumerated radius vector, the number of leaves is at most
\[
 (2k^2)^{k^2}\,2^{k^2}\,k^k
 =2^{O(k^2\log(k+1))}.
\]
The depth is $O(k^2)$, so the same asymptotic bound applies to the
number of nodes. Each path requires polynomial work apart from these
branches, including at most $k+1$ maximum-flow computations. Combining this with the radius enumeration of
Lemma~\ref{lem:guess-radii} and the label counts in Section~\ref{sec:prelim}
gives total running time
\begin{align*}
2^{O(k^2\log(k+1)+k\log(2k/\epsilon))}n^{O(1)}.
\end{align*}

Finally, running the algorithm with precision $\epsilon/5$ from the
beginning yields approximation factor $5+\epsilon$ without changing
the asymptotic running time. This proves Theorem~\ref{thm:hard}.
In particular, the algorithm is
deterministic: both the oracle answers and the common threshold are
handled by exhaustive enumeration within the stated bound.

\section{A $(3+\epsilon)$-Approximation  for Uniform Hard Capacities}\label{sec:uniform}

We prove Theorem~\ref{thm:uniform}  for uniform capacities $u_i=u$. All oracle answers refer to a fixed optimum whose clusters are ordered as in Section~\ref{sec:prelim}. For the boundary case, return the empty solution if $C=\emptyset$, and report infeasibility if $|C|>u\min\{k,|F|\}$.

For $k\ge 2$, let $H=\{\ell\in[k]: |C_\ell^*|>u/(2k^3)\}$ be the \emph{heavy} labels and $L=[k]\setminus H$ the \emph{light} labels. The light clusters together contain at most $b=\lfloor u/(2k^2)\rfloor$ clients.  A facility is safe for $\ell$ in the sense of Section~\ref{sec:hard}. In each query for a safe facility, use the same fixed ordering to break ties. If the query specifies an eligible set without a score, assign equal scores to that set.
We define the main procedure in Algorithm \ref{alg:Construct-Uniform-Solution}.

For each heavy label $\ell\in H$, the oracle returns an arbitrary representative $p_\ell\in C_\ell^*$ from the fixed optimal solution. Since $d(p_\ell,i_\ell^*)\le r_\ell^*\le r_\ell$, the search ball $\ball_F(p_\ell,r_\ell)$ contains $i_\ell^*$. The safety of earlier choices ensures that $i_\ell^*$ is still unused when $\ell$ is processed.
\begin{algorithm}[htbp]
\caption{\textsc{Construct-Uniform-Solution}}\label{alg:Construct-Uniform-Solution}
\begin{algorithmic}[1]
\Require Instance $(F,C,d,u,k)$, precision $\epsilon/3$, and oracle access
 \State Run the initialization procedure of Section~\ref{sec:prelim}
\If{$k=1$} \State \Return the exact solution obtained by scanning $F$ \EndIf
\State Query the oracle for the heavy set $H$ and set $L\gets[k]\setminus H$
\State  $P\gets\emptyset$, $\mathcal B\gets\emptyset$, $M\gets F$
\For{each $\ell\in H$}
  \State Query the oracle for a representative $p_\ell\in C_\ell^*$
  \State Query a safe $i_\ell$ for $\ell$ in $M\cap\ball_F(p_\ell,r_\ell)$\label{line:safe-oracle}
  \State Add the base ball $\ball_C(i_\ell,3r_\ell)$ with label $\ell$ to $\mathcal B$;
    $M\gets M\setminus\{i_\ell\}$
\EndFor
\State $A\gets L\setminus\{\ell:\mathcal B\text{ contains a ball labeled }\ell\}$
\State $\mathcal S\gets{}$ \Call{Repair}{$A,P,\mathcal B,M,r$}
\State \Return the feasible solution $\mathcal S$
\end{algorithmic}
\end{algorithm}

Initially $\mathcal B$ is empty. After the heavy-label loop, the repair state consists of the unrepresented labels $A\subseteq L$, the set $P$ of disjoint ordered pairs, the labeled balls $\mathcal B$, and the unused facilities $M$. The labels with a single base ball are determined by
\begin{align*}
J &= [k]\setminus\left(A\cup\bigcup_{(q,h)\in P}\{q,h\}\right).
\end{align*}
Each $\ell\in J$ has a base ball of radius $3r_\ell$. Each pair $(q,h)\in P$ uses a base ball of radius $2r_q+3r_h$ labeled $h$ and a repair ball of radius $r_q$ labeled $q$.

A state is consistent if every open facility is safe for its label, each single base ball covers its optimal cluster, and each paired base ball covers $C_q^*\cup C_h^*$ while its repair ball covers at least $b$ clients of $C_q^*$. With oracle answers, the initialization is consistent: $i_\ell^*$ is eligible at line-\ref{line:safe-oracle} in Algorithm \ref{alg:Construct-Uniform-Solution}, and $d(i_\ell,i_\ell^*)\le 2r_\ell$ ensures that the base ball covers $C_\ell^*$.

\textsc{Repair}(Algorithm~\ref{alg:Repair(SoCG)}) updates the state until integral maximum flow assigns every client and returns the resulting feasible solution $\mathcal S$.

\subsection{Repairing a Hall Violation}

Algorithm~\ref{alg:Repair(SoCG)} completes the state passed by Algorithm~\ref{alg:Construct-Uniform-Solution}. Each round
tests the current balls by integral maximum flow. A full flow gives
the final solution. Otherwise, the algorithm extracts a Hall violation and calls \textsc{Find-Repair}(Algorithm~\ref{alg:Find-Repair(SoCG)}). In a consistent state, with oracle answers, this call returns a consistency-preserving addition or pairing, which Algorithm~\ref{alg:Repair(SoCG)} applies.

We next define two state update operations as follows:
\begin{itemize}
    \item  $\mathsf{Add}(q, i)$: add the base ball $(i,3r_q)$ with label $q$ to $\mathcal B$, and set $A\gets A\setminus\{q\}$ and $M\gets M\setminus\{i\}$.
    \item $\mathsf{Pair}(q,h,y,s)$:  let $i_q$ be the current center of the ball labeled $q$.
         Replace that ball by the repair ball $(s,r_q)$ with label $q$, and
         add the base ball $(y,2r_q+3r_h)$ with label $h$.
        Set $P\gets P\cup\{(q,h)\}$, $A\gets A\setminus\{h\}$ and $M\gets(M\cup\{i_q\})\setminus\{y,s\}$.
\end{itemize}

\begin{algorithm}[h]
\caption{\textsc{Repair}$(A,P,\mathcal B,M,r)$}\label{alg:Repair(SoCG)}
\begin{algorithmic}[1]
\State $t_0\gets|A|$
\For{$v=0,\ldots,t_0$}
    \State Compute an integral maximum flow $f$ for $\mathcal B$
        with capacity $u$ per ball, using the maximum-flow test of Algorithm~\ref{alg:classify-active-index}
    \If{$f$ assigns every client}
        \State \Return the solution $\mathcal S$ induced by $f$
    \EndIf
    % \If{$A=\emptyset$}
    %     \State \Return $\emptyset$
    % \EndIf
    \State Extract a Hall violation $X$ from the minimum cut
    % \State Let $J$ be the current set of labels with a single base ball
    \State $T\gets\{\ell\in J:X\cap\ball_C(i_\ell,3r_\ell)
        \ne\emptyset\}$
    \State Query the oracle for $h\in A$ with $X\cap C_h^*\ne\emptyset$
    \State $o\gets{}$ \Call{Find-Repair}{$X,T,h,A,(i_\ell)_{\ell\in T},M$}

    \If{$o=\mathsf{Add}(q,i)$}
         \State Apply $\mathsf{Add}(q,i)$, as described in text
    \Else ~ $o=\mathsf{Pair}(q,h,y,s)$
        \State Apply $\mathsf{Pair}(q,h,y,s)$, as described in text
    \EndIf
\EndFor

\end{algorithmic}
\end{algorithm}

Each successful repair removes one label from $A$. Thus the initial
value $t_0=|A|$ bounds the number of repairs, and $t_0+1$ flow tests suffice.

\begin{lemma}\label{lem:Structure-of-Hall-Violations(SoCG)}
   Let $X$ be a Hall violation in a consistent state, and let $T$ be
the labels whose single base balls meet $X$. Then
$X\subseteq\bigcup_{\ell\in T\cup A}C_\ell^*$,
$X\cap\bigcup_{h\in A}C_h^*\ne\emptyset$, and
$|X\cap C_\ell^*|>u-b$ for every $\ell\in T$.
\end{lemma}
\begin{proof}
Let $\Gamma(X)$ be the open balls meeting $X$, and let $T'$ label
their base balls, using $q$ for the paired base ball of $(q,h)\in P$.
The clusters indexed by $A$ or by second endpoints of pairs together
contain at most $b$ clients, since all these labels lie in $L$.
Consistency therefore gives
\begin{align*}
u|\Gamma(X)| < |X| &\le b+\sum_{\ell\in T'}|X\cap C_\ell^*|.
\end{align*}
Each summand is at most $u$, and $b<u$, so no repair ball meets $X$.
Hence $|\Gamma(X)|=|T'|$, and every summand exceeds $u-b$.

If a paired base ball for $(q,h)$ met $X$, then $q\in T'$.
Its repair ball contains at least $b$ clients of $C_q^*$ outside
$X$, giving $|X\cap C_q^*|\le u-b$, a contradiction. Thus $T'=T$,
and consistency implies $X\subseteq\bigcup_{\ell\in T\cup A}C_\ell^*$.
If $X$ met no cluster indexed by $A$, we would have
$|X|\le u|T|=u|\Gamma(X)|$, contradicting the Hall violation. 
\end{proof}

\subsection{Finding a Repair}
Algorithm~\ref{alg:Find-Repair(SoCG)} searches for one repair for the Hall violation $X$.
It fixes the unused label $h$ chosen by Algorithm~\ref{alg:Repair(SoCG)} and starts with
$Q'=X$. In each trial, it chooses a client $x\in Q'$ within distance
$r_h$ of the candidate facility $y$ and queries its label $q$.
In a consistent state, Lemma~\ref{lem:Structure-of-Hall-Violations(SoCG)} gives $X\subseteq\bigcup_{t\in A\cup T}C_t^*$. With oracle answers, the label $q$ returned for $x\in X$ therefore belongs to $A\cup T$.
\begin{itemize}
    \item If $q\in A$, the algorithm returns an addition for $q$, which may
differ from $h$.
\item  If $q\in T$, it tests whether the ball of radius
$2r_q+3r_h$ about $y$ covers $C_h^*$.
\end{itemize}
 A positive answer allows
the algorithm to use \textsc{Repair-Candidates}(Algorithm~\ref{alg:Repair-Candidates(SoCG)}) to find a repair
center and return the pair $(q,h)$. A negative answer removes
$\ball_C(y, 2r_q+r_h)$ from $Q'$ and starts another
trial with the same $h$. Algorithm~\ref{alg:Repair(SoCG)} applies the returned operation
and tests feasibility again.

\begin{algorithm}[h]
\caption{\textsc{Find-Repair}$(X,T,h,A,(i_\ell)_{\ell\in T},M)$}\label{alg:Find-Repair(SoCG)}
\begin{algorithmic}[1]
\State $Q'\gets X$
\For{$v=1,\ldots,k$}
    \State Query the oracle for the first facility $y\in M$ safe for $h$
        with $\ball_C(y,r_h)\cap Q'\ne\emptyset$

    \State Choose $x\in\ball_C(y,r_h)\cap Q'$ and
        query the oracle for the label $q$ with $x\in C_q^*$
    \If{$q\in A$}
        \State Query the oracle for the first facility $i$ safe for $q$
            in $M\cap\ball_F(x,r_q)$

        \State \Return $\operatorname{Add}(q,i)$
    \EndIf

    \State Query the oracle whether $C_h^*\subseteq\ball_C(y,2r_q+3r_h)$
    \If{yes}
        \State $V\gets(M\cup\{i_q\})\setminus\{y\}$
        \State $G\gets{}$ \Call{Repair-Candidates}{$q,V$}
        \State Query the oracle for $s\in G$ with
            $|\ball_C(s,r_q)\cap C_q^*|\ge b$

        \State \Return $\mathsf{Pair}(q,h,y,s)$
    \EndIf
    \State $Q'\gets Q'\setminus\ball_C(y,2r_q+r_h)$
\EndFor

\end{algorithmic}
\end{algorithm}

\begin{algorithm}[h]
\caption{\textsc{Repair-Candidates}$(q,V)$}\label{alg:Repair-Candidates(SoCG)}
\begin{algorithmic}[1]
\State $G\gets\emptyset$ and $Q''\gets C$
\For{$v=1,\ldots,k+1$}
    \State Query the oracle for a facility $w\in V$ safe for $q$
        maximizing $|\ball_C(w,r_q)\cap Q''|$,
        breaking ties by the fixed order
    \State $D\gets\ball_C(w,r_q)\cap Q''$
    \If{$D=\emptyset$}
        \Return $G$
    \EndIf
    \State $G\gets G\cup\{w\}$ and $Q''\gets Q''\setminus D$
\EndFor
\State \Return $G$
\end{algorithmic}
\end{algorithm}
\begin{lemma}\label{lem:Existence-of-a-Repair-Center(SoCG)}
Suppose $i_q^*\in V$, $b\ge1$, and $|C_q^*|>u-b$. With oracle answers,
Algorithm~\ref{alg:Repair-Candidates(SoCG)} returns a set $G$ containing a facility $s$ safe for $q$
such that $|\ball_C(s,r_q)\cap C_q^*|\ge b$.
\end{lemma}
\begin{proof}
Suppose each center added to $G$ covers at most $b-1$ clients of
$C_q^*$. Before round $v$, at most $(v-1)(b-1)$ such clients have
been removed, so more than $u-vb$ remain. The optimal facility
$i_q^*$ is eligible and covers all these clients. Hence the set $D_v$
selected in round $v$ has size greater than $u-vb>0$ for $v\le k+1$.

The algorithm therefore completes all $k+1$ rounds. The deleted
sets are disjoint, so
\begin{align*}
|C|
&\ge \sum_{v=1}^{k+1}|D_v|
 > (k+1)u-\frac{(k+1)(k+2)}{2}b
 > ku.
\end{align*}
The last inequality uses $b\le u/(2k^2)$ and $k\ge2$. This
contradicts $|C|\le ku$, which holds for the fixed feasible optimum. 
    \end{proof}

\begin{lemma}\label{lem:consistency-preserving(SoCG)}
With oracle answers, Algorithm~\ref{alg:Find-Repair(SoCG)} returns a consistency-preserving
addition or pairing within $k$ trials.  
\end{lemma}
\begin{proof}
Maintain $\emptyset\ne X\cap C_h^*\subseteq Q'\subseteq X$.
Since $h\in A$, safety of the open facilities gives $i_h^*\in M$,
so the query for $y$ succeeds. Lemma~\ref{lem:Structure-of-Hall-Violations(SoCG)} gives $q\in A\cup T$.

If $q\in A$, then $i_q^*\in M\cap\ball_F(x,r_q)$.
The selected safe center $i$ covers $C_q^*$ within radius $3r_q$,
since $d(i,x)\le r_q$ and $\operatorname{diam}(C_q^*)\le2r_q$.

If $q\in T$, let $D=\ball_C(y,2r_q+r_h)$.
The same diameter bound gives $C_q^*\subseteq D$. If $C_h^*\subseteq\ball_C(y,2r_q+3r_h)$,
the expanded ball covers both clusters. Releasing $i_q$ makes
$i_q^*$ available, and safety of $y$ for $h$ ensures $y\ne i_q^*$.
Thus $i_q^*\in V$. Since $h$ is a nonempty light cluster's label,
$b\ge1$, and Lemma~\ref{lem:Structure-of-Hall-Violations(SoCG)} gives $|C_q^*|>u-b$. Lemma~\ref{lem:Existence-of-a-Repair-Center(SoCG)} supplies
the repair center in $V$, completing the pairing.

If $C_h^*\nsubseteq\ball_C(y,2r_q+3r_h)$, then $D\cap C_h^*=\emptyset$, since any intersection
point would put all of $C_h^*$ within radius $2r_q+3r_h$ of $y$.
Deleting $D$ therefore preserves the invariant and eliminates $q$
from subsequent trials. There are at most $|T|\le k-1$ such
rejections.
\end{proof}   

\subsection{Approximation Guarantee and Oracle Elimination}
\begin{lemma}\label{lem:Uniform-of-Cost(SoCG)}
    With oracle answers for a fixed optimum, Algorithm~\ref{alg:Construct-Uniform-Solution} returns a feasible solution using at most $k$ distinct facilities and having cost at most $(3+\epsilon)\opt$.
\end{lemma}
\begin{proof}
For $k=1$, the scan is exact. For $k\ge2$, the initialization is
consistent. By Lemma~\ref{lem:consistency-preserving(SoCG)}, each repair preserves consistency and
removes one label from $A$. If $A$ becomes empty, Lemma~\ref{lem:Structure-of-Hall-Violations(SoCG)} rules out a Hall violation. Thus Algorithm~\ref{alg:Repair(SoCG)} returns a full integral assignment.

An addition uses an unused facility. A pairing releases the old center and opens two distinct available facilities. Thus the $k-|A|$ open balls have distinct centers. A single label $\ell$ contributes radius $3r_\ell$, and a pair $(q,h)$ contributes $(2r_q+3r_h)+r_q=3(r_q+r_h)$. The actual service radii are bounded by the ball radii, so the rounding bound in Section~\ref{sec:prelim} gives
\begin{align*}
\operatorname{cost}(\mathcal S)
&\le 3\sum_{\ell\in[k]\setminus A}r_\ell
 \le 3\sum_{\ell\in[k]}r_\ell
 \le (3+\epsilon)\opt,
\end{align*}
where the last inequality follows from Lemma~\ref{lem:guess-radii} with precision $\epsilon/3$.
\end{proof}

\paragraph{Eliminating the oracle}
For each label count considered in Section~\ref{sec:prelim},  enumerate the radius vectors of Lemma~\ref{lem:guess-radii} with precision $\epsilon/3$, discarding counts with $|C|>ku$, and branch over the $2^k$ choices of $H$. Use the
top-$k$ rule of Appendix~\ref{app:hard-oracle} for every safe-facility query. The
remaining repair queries branch over $h\in A$, $q\in[k]$. When $q\in T$, also branch on
whether $C_h^*\subseteq\ball_C(y,2r_q+3r_h)$.
In the affirmative branch, enumerate $s\in G$, where $|G|\le k+1$.

For each profile, sample one independent uniform representative
$p_\ell\in C$ per label in each trial and reuse these samples
across its branches. For the correct profile and any heavy label
$\ell$, we have $|C_\ell^*|>u/(2k^3)$ and $|C|\le ku$, so
\begin{align*}
\Pr[p_\ell\in C_\ell^*]
&=\frac{|C_\ell^*|}{|C|}>\frac{1}{2k^4}.
\end{align*}
Thus a trial contains a consistent execution with probability at
least $(2k^4)^{-k}$. With $\lceil 2(2k^4)^k\ln n\rceil$ trials per
profile,
the probability that none of these trials  produces a consistent initialization
is at most
\begin{align*}
    (1- \frac{1}{2^k k^{4k}})^{\left\lceil (2k^4)^k 2\ln n\right\rceil}
\leq e^{-\frac{1}{2^k k^{4k}} \cdot \left\lceil 2(2k^4)^k \ln n\right\rceil}
\leq \frac{1}{n^2}.
\end{align*}
So Lemma~\ref{lem:Uniform-of-Cost(SoCG)} yields a $(3+\epsilon)$-approximation with
probability at least $1-n^{-2}$. Return the cheapest feasible
solution found.

Each path has at most $k$ repairs. Each repair uses at most $k$
trials of Algorithm~\ref{alg:Find-Repair(SoCG)} and one call to Algorithm~\ref{alg:Repair-Candidates(SoCG)}, giving
$O(k^2)$ queries with at most $k+1$ answers each. Including all label counts, rounded profiles, and sampling trials,
the total running time is $2^{O(k^2\log(k+1)+k\log(2k/\epsilon))}n^{O(1)}.$

\section{A $(4+\epsilon)$-Approximation for Soft Capacities}\label{sec:nonuniform-soft(SoCG)}
Use the fixed optimum and rounded profile of Section~\ref{sec:prelim} with precision
$\epsilon/4$, with the
boundary cases of Section~\ref{sec:prelim}.

We use the expanded facility set of Definition~\ref{def:capa-sum-radii}.
Every candidate solution opens a set $A\subseteq F$ of distinct facilities.
When selecting an additional facility, we restrict the search to
$F\setminus A$. As long as $|A|<k$, at least one copy of every input
facility remains available. These copies have identical capacities
and distances, so excluding facilities already selected does not
change the best achievable score or capacity at any location.
Each $i\in A$ has its own node in the flow of the maximum-flow formulation.

\subsection{The Main Procedure}
Let $I$ contain the represented labels and $U=[k]\setminus I$. For
each $\ell\in I$, the state $\mathcal R=(I,(p_\ell,i_\ell)_{\ell\in I})$
 stores a representative $p_\ell$ and a base facility $i_\ell\in F$ with
allowed radius $3r_\ell$.  A state is \emph{consistent} if $p_\ell\in C_\ell^*$ for
 all $\ell\in I$. In this case an unused copy of the input facility
underlying $i_\ell^*$ is eligible when selecting $i_\ell$, so
$u_{i_\ell}\ge u_{i_\ell^*}\ge |C_\ell^*|$. The representative
argument of Section~\ref{sec:uniform} also gives
$C_\ell^*\subseteq\ball_C(i_\ell,3r_\ell)$.

A representative query returns a pair $(h,x)$ in the support of the
specified distribution on $U\times C$ with $x\in C_h^*$. The
distributions use only the current state and the computed flows.
Section~\ref{subsec:Approximation Guarantee and Oracle Elimination} replaces these queries by sampling. 
With oracle answers for the fixed optimum, $\textsc{Construct-Soft-Solution}$(Algorithm~\ref{alg:Construct-Soft-Solution(SoCG)}) maintains a
consistent state. 

\begin{algorithm}[h]
\caption{\textsc{Construct-Soft-Solution}}\label{alg:Construct-Soft-Solution(SoCG)}
\begin{algorithmic}[1]
\Require Instance $(F,C,d,(u_i)_{i\in F},k)$,
    precision $\epsilon/4$, and oracle access
\State Run the initialization procedure in Section~\ref{sec:prelim}
\State $I\gets\emptyset$ and $U\gets[k]$
\For{$v=1,\ldots,k$}
    \State $w\gets{}$ \Call{Augmented-Flow}{$I,(i_\ell)_{\ell\in I},r$}
    \If{$w$ is a Hall-violating set $X$}
        \State Query the oracle for $(h,x)$ under the uniform sample on $U\times X$
    \Else
        \State Let $f$ be the fractional assignment returned in $w$
        \State $z\gets{}$ \Call{Complete}{$I,(i_\ell)_{\ell\in I},f,r$}
        \If{$z$ is a feasible solution $\mathcal S$}
            \State \Return $\bigl(\mathcal S,(I,(p_\ell,i_\ell)_{\ell\in I})\bigr)$
        \EndIf
        \State Extract the representative pair $(h,x)$ from $z$
    \EndIf
    \State Set $p_h\gets x$ and choose a maximum-capacity facility
         $i_h\in\ball_F(p_h,r_h)\setminus\{i_\ell:\ell\in I\}$
    \State Construct the base ball
        $\mathcal B_h\gets\ball_C(i_h,3r_h)$ for label $h$
    \State $I\gets I\cup\{h\}$ and $U\gets U\setminus\{h\}$
\EndFor
\State Obtain a full integral assignment $\mathcal S$ in
    $(\mathcal B_\ell)_{\ell\in I}$ with the original capacities by the maximum-flow
\State \Return $\bigl(\mathcal S,(I,(p_\ell,i_\ell)_{\ell\in I})\bigr)$
\end{algorithmic}
\end{algorithm}

Each extension adds a representative $p_h\in C_h^*$
for a new label $h$ and removes $h$ from $U$. If $U=\emptyset$,
 the base facilities can serve their respective optimal clusters at their
original capacities.
We use the base locations stored in the terminal
state $\mathcal R$ to construct a second candidate solution. Any extra
 facilities opened to repair overloads belong only to $\mathcal S$. We describe this in detail later in Section~\ref{app:3.795}.

\subsection{Constructing an Augmented Flow}
Algorithm~\ref{alg:Augmented-Flow(SoCG)} tests the current base balls with a temporary capacity increase. Algorithm~\ref{alg:Construct-Soft-Solution(SoCG)} stores its output in $w$. A full fractional assignment is passed to \textsc{Complete}(Algorithm~\ref{alg:Complete(SoCG)}). A Hall-violating set $X$
determines the next representative query, whose sampling distribution
is uniform on $U\times X$.

In the first iteration, $I=\emptyset$, so the maximum flow has
value zero and Algorithm~\ref{alg:Augmented-Flow(SoCG)} returns $X=C$ as a Hall-violating set.

\begin{algorithm}[h]
\caption{{\textsc{Augmented-Flow}$(I,(i_\ell)_{\ell\in I},r)$}}\label{alg:Augmented-Flow(SoCG)}
\begin{algorithmic}[1]
\State Compute a maximum flow  using the base balls
    $\mathcal B_\ell$ and capacities $(1+1/k)u_{i_\ell}$
\If{the flow has value $|C|$}
    \State \Return the fractional assignment $f=(f_{j, \ell})_{j\in C,\ell\in I}$
\EndIf
\State \Return the set $X$ of clients reachable from the source in the residual network of the maximum flow
\end{algorithmic}
\end{algorithm}

\begin{lemma}\label{lem:uniform sample of (h,x)}
Suppose Algorithm~\ref{alg:Augmented-Flow(SoCG)} returns a violating set $X$ from a consistent
state with $U\ne\emptyset$. A uniform sample of $(h,x)$ from $U\times X$
satisfies $x\in C_h^*$ with probability at least $\frac1{2k^2}$.
\end{lemma}
\begin{proof}
Let $\Gamma(X)=\{\ell\in I:\mathcal B_\ell\cap X\ne\emptyset\}$.
If a represented cluster $C_\ell^*$ meets $X$, then
$\ell\in\Gamma(X)$ because $C_\ell^*\subseteq\mathcal B_\ell$.
By the max-flow min-cut theorem, we have $|X|>\left(1+\frac1k\right)\sum_{\ell\in\Gamma(X)}u_{i_\ell}$.
Since $u_{i_\ell}\ge u_{i_\ell^*}\ge |C_\ell^*|$
for every $\ell\in I$, we have 
\begin{align*}
\left|X\cap\bigcup_{\ell\in I}C_\ell^*\right|
&\le\sum_{\ell\in\Gamma(X)}|C_\ell^*|
\le \sum_{\ell\in\Gamma(X)}u_{i_\ell}
 < \frac{k}{k+1}|X|.
\end{align*}
Hence more than $|X|/(k+1)$ clients in $X$ belong to unused
clusters. For each such client $x$, exactly one label $h\in U$
satisfies $x\in C_h^*$. Therefore a uniform draw from $U\times X$
satisfies
\begin{align*}
\Pr[x\in C_h^*]
&=\frac{\left|X\cap\bigcup_{t\in U}C_t^*\right|}{|U|\,|X|}
 >\frac{1}{(k+1)|U|}\ge\frac{1}{2k^2},
\end{align*}
where the last inequality follows from $|U|\le k$.
\end{proof}

\subsection{Completing the Base Balls}
Algorithm~\ref{alg:Complete(SoCG)} is called when Algorithm~\ref{alg:Augmented-Flow(SoCG)} returns a full fractional
assignment $f$ in the current base balls. Let $U=[k]\setminus I$
be the set of unused labels. For each mapping $\phi:U\to I$,
let $T_\ell=\phi^{-1}(\ell)$ for each $\ell\in I$. We use the expanded ball $\ball_C(i_\ell,R_\ell)$ with temporary capacity
$v_\ell$, where
\begin{align*}
    R_\ell =
\begin{cases}
3r_\ell, & T_\ell = \emptyset,\\[2pt]
3r_\ell + 2\max_{h\in T_\ell} r_h, & T_\ell \ne \emptyset,
\end{cases}
\qquad
v_\ell =
\begin{cases}
u_{i_\ell}, & T_\ell = \emptyset,\\[2pt]
u_{i_\ell} + \lfloor u_{i_\ell}/k\rfloor, & T_\ell \ne \emptyset.
\end{cases}
\end{align*}

For each mapping, we use the maximum-flow  to test whether all clients can be
assigned integrally to these balls. For the first mapping that admits
such an assignment, we pass the assigned client sets to
\textsc{Overload-Repair}(Algorithm~\ref{alg:Overload-Repair(SoCG)}),  since a base facility may exceed its original
capacity. We return the result of that call, which is either a feasible
solution or a representative pair. If no mapping admits a full
assignment, we use $f$ to query the oracle for a representative pair
$(h,x)$ with $h\in U$ and $x\in C_h^*$.

\begin{algorithm}[h]
\caption{\textsc{Complete}$(I,(i_\ell)_{\ell\in I},f,r)$}\label{alg:Complete(SoCG)}
\begin{algorithmic}[1]
\State $U\gets[k]\setminus I$
\ForAll{$\phi:U\to I$}
  \State Compute an integral maximum flow using $\left(\ball_C(i_\ell, R_\ell)\right)_{\ell\in I}$ with capacities $(v_\ell)_{\ell\in I}$
  \If{the flow is full}
    \State Let $G_\ell$ be the  clients assigned to facility $i_\ell$ for each $\ell\in I$
    \State \Return \Call{Overload-Repair}{$I,(i_\ell,G_\ell)_{\ell\in I},r$}
  \EndIf
\EndFor
\State Set $w_\ell\gets\sum_{j\in C}f_{j,\ell}$ and $I'\gets\{\ell\in I:w_\ell>0\}$
\State Query the oracle under the following sample. Choose $\ell$ uniformly in $I'$, then
  $x$ with probability $f_{x,\ell}/w_\ell$, and independently $h$ uniformly in $U$
\State \Return the representative pair $(h,x)$
\end{algorithmic}
\end{algorithm}

 Let $f(C_h^*,\ell)=\sum_{j\in C_h^*} f_{j\ell}$.
 We call $h\in U$ \emph{mergeable} if some $\ell\in I$ has $f(C_h^*,\ell)>0$ and $u_{i_\ell}\ge k^2|C_h^*|$.
\begin{lemma}\label{lem:nonmergeable}
    When Algorithm~\ref{alg:Complete(SoCG)} makes a representative query, for every nonmergeable $h\in U$, the sampled client $x$ satisfies $\Pr[x\in C_{h}^*]\ge \frac{1}{2k^3}$.
\end{lemma}
\begin{proof}
Let $I''=\{\ell\in I:f(C_{h}^*,\ell)>0\}\subseteq I'$. For
$\ell\in I''$, nonmergeability gives
$w_\ell\le(1+1/k)u_{i_\ell}<2k^2|C_{h}^*|$. Since $f$ assigns
all clients, $\sum_{\ell\in I}f(C_{h}^*,\ell)=|C_{h}^*|$.
Therefore
\begin{align*}
\Pr[x\in C_{h}^*]
&=\frac{1}{|I'|}\sum_{\ell\in I''}\frac{f(C_{h}^*,\ell)}{w_\ell}
 \ge\frac{1}{2k^2|I'|}\ge\frac{1}{2k^3}.
\end{align*}
The last inequality follows from $|I'|\le k$.
\end{proof}
\begin{lemma}\label{lem:mergeable}
    In a consistent state, if every $h\in U$ is
mergeable, some mapping $\phi$ yields a full integral flow.
\end{lemma}
\begin{proof}
    Map each $h$ to a witness $\ell$ of mergeability. A client
$x\in C_h^*$ with $f_{x\ell}>0$ lies within $3r_\ell$ of $i_\ell$.
Since $C_h^*$ has diameter at most $2r_h$, the expanded ball covers
that cluster. Assign $C_\ell^*$ and all clusters indexed by $T_\ell$
 to facility $i_\ell$. The original capacity suffices for $C_\ell^*$.
For nonempty $T_\ell$, the additional load is an integer at most
$|T_\ell|u_{i_\ell}/k^2\le u_{i_\ell}/k$, and thus fits the
augmentation $\lfloor u_{i_\ell}/k\rfloor$.
\end{proof}

Suppose the current state is consistent and no mapping yields a full
integral flow. By Lemma~\ref{lem:mergeable}, some label $t_0\in U$ is nonmergeable.
Since Algorithm~\ref{alg:Complete(SoCG)} samples $h$ uniformly from $U$ and independently
of $x$, Lemma~\ref{lem:nonmergeable} and $|U|\le k$ imply 
\begin{align*}
    \Pr[x\in C_h^*]
\ge \Pr[h=t_0,x\in C_{t_0}^*]
= \frac{1}{|U|}\Pr[x\in C_{t_0}^*]
\ge \frac{1}{2k^3|U|}\geq \frac{1}{2k^4}.
\end{align*}

\subsection{\texorpdfstring{Repairing Overloaded  Facilities}{Repairing Overloaded Facilities}}
For the first full integral flow in Algorithm~\ref{alg:Complete(SoCG)}, let
$V=\{\nu\in I:|G_\nu|>u_{i_\nu}\}$  index the overloaded base facilities
and let $e_\nu=|G_\nu|-u_{i_\nu}$ for each $\nu\in V$.
Each $\nu\in V$ has $T_\nu\ne\emptyset$, so $|V|\le |U|$.
Moreover, $e_\nu\le\lfloor u_{i_\nu}/k\rfloor$ implies
$(k+1)e_\nu\le |G_\nu|$.

For each mapping $\lambda:V\to I$, let $V_\ell=\lambda^{-1}(\ell)$.
We start with the open set
$A=\{i_\ell:\ell\in I\}$ and select one repair facility of radius
$r_\ell$ for each nonempty group $V_\ell$. Choose these facilities
successively from $F\setminus A$, adding each selected facility to $A$.
There are at most $|V|$ nonempty groups, so at most $|I|+|V|\le k$
facilities are selected. An unused copy of every input facility
therefore remains available before each selection, even if several
groups use the same location. When $V=\emptyset$, the empty mapping
leaves the assignment intact. For each nonempty group $V_\ell$, let
$E_\ell=\sum_{\nu\in V_\ell}e_\nu$. A facility $s_\ell\in F\setminus A$
is eligible for this group if

\begin{align*}
u_{s_\ell}&\ge E_\ell,\qquad
\left|G_\nu\cap\ball_C(s_\ell,r_\ell)\right|
\ge e_\nu\quad(\nu\in V_\ell).
\end{align*}

\begin{algorithm}[h]
\caption{\textsc{Overload-Repair}$(I,(i_\ell,G_\ell)_{\ell\in I},r)$}\label{alg:Overload-Repair(SoCG)}
\begin{algorithmic}[1]
\State Compute $V$ and $(e_\nu)_{\nu\in V}$ as describe in text
\ForAll{$\lambda:V\to I$}
  \State $A\gets\{i_\ell:\ell\in I\}$
  \State  For each nonempty $V_\ell$, select an eligible $s_\ell\in F\setminus A$ and set $A\gets A\cup\{s_\ell\}$; abandon this mapping if a selection fails
  \If{ every nonempty group has a selected facility}
    \State  Open the selected repair facilities $s_\ell$
 \State For each $\nu\in V$, set $\ell=\lambda(\nu)$ and move any
       $e_\nu$ clients from $G_\nu\cap\ball_C(s_\ell,r_\ell)$
        to repair facility $s_\ell$ for group $V_\ell$
    \State \Return  the facility set $A$ and resulting assignment
  \EndIf
\EndFor
\State Query the oracle under the following sample. Choose $\nu$ uniformly in $V$, then
    $x$ uniformly in $G_\nu$, and independently $h$ uniformly in $U=[k]\setminus I$
\State \Return the representative pair $(h,x)$
\end{algorithmic}
\end{algorithm}
The $G_\nu$ are disjoint.  Each repaired base facility loses its excess
$e_\nu$, and each repair facility receives $E_\ell$ clients within its
radius $r_\ell$. Thus the resulting assignment respects the original
 capacities and opens the set $A\subseteq F$ with $|A|\le |I|+|V|\le k$.

\begin{lemma}\label{lem:no-repair-mapping}
    Suppose the current state is consistent and no repair mapping succeeds.
For a pair $(h,x)$ sampled according to the distribution in Algorithm~\ref{alg:Overload-Repair(SoCG)},
we have $\Pr[x\in C_h^*]\ge 1/(2k^3)$.
\end{lemma}

\begin{proof}
Suppose that for every $\nu\in V$ there is an $\ell\in I$ with
$|G_\nu\cap C_\ell^*|\ge e_\nu$. Define $\lambda(\nu)$ to be
such an $\ell$. For each nonempty group $V_\ell$, the facility
$i_\ell^*$ can serve at least $e_\nu$ clients from each $G_\nu$
with $\nu\in V_\ell$, since
$C_\ell^*\subseteq\ball_C(i_\ell^*,r_\ell)$.
The sets $G_\nu$ are disjoint, so its capacity also suffices:
\begin{align*}
E_\ell
&=\sum_{\nu\in V_\ell}e_\nu
 \le\sum_{\nu\in V_\ell}|G_\nu\cap C_\ell^*|
 \le |C_\ell^*|
 \le u_{i_\ell^*}.
\end{align*}
 An unused copy at the location of $i_\ell^*$ is available when each
repair facility is selected, since fewer than $k$ facilities have been
selected so far. Thus $\lambda$ would succeed, contrary to the hypothesis.

Hence some $\nu_0\in V$ satisfies $|G_{\nu_0}\cap C_\ell^*|<e_{\nu_0}$
for every $\ell\in I$. Since the optimal clusters partition $C$ and
$(k+1)e_{\nu_0}\le |G_{\nu_0}|$, the fraction of clients in
$G_{\nu_0}$ belonging to unrepresented clusters is
\begin{align*}
1-\frac{\sum_{\ell\in I}|G_{\nu_0}\cap C_\ell^*|}{|G_{\nu_0}|}
&>1-\frac{|I|e_{\nu_0}}{|G_{\nu_0}|}
 \ge 1-\frac{|I|}{k+1}
 \ge \frac{1}{k+1}.
\end{align*}
Algorithm~\ref{alg:Overload-Repair(SoCG)} samples $\nu_0$ with probability $1/|V|$. Conditional
on this choice, it samples a client from an unrepresented cluster
with probability greater than $1/(k+1)$. The independent uniform
sample $h\in U$ matches that client's label with probability $1/|U|$.
Therefore
\begin{align*}
\Pr[x\in C_h^*]
&> \frac{1}{|V|(k+1)|U|}
 \ge \frac{1}{2k^3}.
\end{align*}
The last inequality follows from $|V|\le k$ and $|U|\leq k$.
\end{proof}

\subsection{Approximation Guarantee and Oracle Elimination}\label{subsec:Approximation Guarantee and Oracle Elimination}

With oracle answers for the fixed optimum, the algorithm returns a
solution and a consistent terminal state.
\begin{lemma}\label{lem:soft-4-app-ratio(SoCG)}
    Every solution $\mathcal S$ returned by Algorithm~\ref{alg:Construct-Soft-Solution(SoCG)}
respects the original capacities,  opens a set of at most $k$ facilities, and has
$\operatorname{cost}(\mathcal S)\le 4B_I+2B_U$ for its terminal state.
\end{lemma}
\begin{proof}
If $U=\emptyset$, Algorithm~\ref{alg:Construct-Soft-Solution(SoCG)} returns a full integral assignment
 to the $k$ base facilities at their original capacities. Its cost is
at most $3B_I$.

Otherwise, let $\phi$ be the mapping for the full flow returned by
Algorithm~\ref{alg:Complete(SoCG)}.  An overloaded facility $i_\nu$ with $\nu\in V$ must have
$T_\nu\ne\emptyset$,  since only such facilities receive additional
capacity. The sets $T_\ell$ partition $U$, so $|V|\le |U|$.
Algorithm~\ref{alg:Overload-Repair(SoCG)}  opens one repair facility per nonempty group $V_\ell$.
There are at most $|V|$ such groups, so  the total number of open facilities
is at most $|I|+|V|\le k$.

The repair moves exactly $e_\nu=|G_\nu|-u_{i_\nu}$ clients out of
 each overloaded facility $i_\nu$. Each repair facility $s_\ell$ receives
$E_\ell\le u_{s_\ell}$ clients within radius $r_\ell$. The clients
 remaining at each base facility still lie within its expanded radius.
Since the $T_\ell$ partition $U$,
\begin{align*}
\sum_{\ell\in I}R_\ell
&=3B_I+2\sum_{\ell\in I:T_\ell\ne\emptyset}
          \max_{h\in T_\ell}r_h
 \le 3B_I+2B_U.
\end{align*}
 The repair facilities contribute at most
$\sum_{\ell\in I:V_\ell\ne\emptyset}r_\ell\le B_I$.
Thus $\operatorname{cost}(\mathcal S)\le 4B_I+2B_U$.
\end{proof}

\paragraph{Eliminating the oracle}
For each label count considered in Section~\ref{sec:prelim},
enumerate the radius
vectors of Lemma~\ref{lem:guess-radii} with precision $\epsilon/4$, as in Section~\ref{sec:hard-threshold}.
Simulate each representative query by one draw from its specified
distribution. Scaling capacities by $k$ in Algorithm~\ref{alg:Augmented-Flow(SoCG)} suffices
to compute $f$ with integer arithmetic.

By Lemmas~\ref{lem:uniform sample of (h,x)}--\ref{lem:no-repair-mapping}, from a consistent state a required draw preserves
consistency with probability at least $1/(2k^4)$ and reduces
$|U|$ by one on that event. A consistent state with $U=\emptyset$
passes the final flow test. Induction on $|U|$ therefore gives
probability at least $(\frac{1}{2k^4})^{|U|}$ of a successful return with a consistent terminal state, including runs that return a solution
before the next draw. Starting at $I=\emptyset$, the bound is $(1/(2k^4))^k$.
With $\lceil2(1/(2k^4))^{-k}\ln n\rceil$ independent runs for the correct
profile, we have no consistent successful run with probability at most $n^{-2}$.

For the correct profile, Lemma~\ref{lem:soft-4-app-ratio(SoCG)} and Section~\ref{sec:prelim} applied with precision
$\epsilon/4$ give
\begin{align*}
\operatorname{cost}(\mathcal S)
&\le 4(B_I+B_U)
 \le (4+\epsilon)\opt.
\end{align*}
Return the cheapest feasible solution, or failure if none is found.
The cost bound holds with probability at least $1-n^{-2}$. Section~\ref{app:3.795} uses $(\mathcal S,\mathcal R)$ from every successful run.

A run tests at most $2k^{k+1}$ mappings, with polynomial work per
mapping. Including all label counts, rounded profiles, and repetitions,
the total running time is $2^{O(k\log(2k/\epsilon))}n^{O(1)}$.

\section{A $(3.795+\epsilon)$-Approximation  for Soft Capacities}\label{app:3.795}

We improve the $(4+\epsilon)$-approximation of Section~\ref{sec:nonuniform-soft(SoCG)} by constructing
a second candidate from the same terminal state and radius profile.
Let $I$ be the set of used labels in the terminal state of Algorithm~\ref{alg:Construct-Soft-Solution(SoCG)},
 namely those with a base facility, and let $U=[k]\setminus I$ be the set of
unused labels.  We retain the base facilities for $I$ and apply the exchanges
of Section~\ref{sec:hard} to $U$. 

Suppose the profile is correct and the terminal state of Algorithm~\ref{alg:Construct-Soft-Solution(SoCG)} is consistent. With oracle answers for the same optimum in Algorithm~\ref{alg:Construct-Exchange-Solution(SoCG)}, the cheaper of the two candidates has cost at most $(3.795+\epsilon)\opt$.

For each successful run of Algorithm~\ref{alg:Construct-Soft-Solution(SoCG)}, retain its solution $\mathcal S$
and call Algorithm~\ref{alg:Construct-Exchange-Solution(SoCG)} with its terminal state
$\mathcal R=(I,(p_t,i_t)_{t\in I})$ and profile $r$. Retain the resulting
solution $\mathcal S'$ if the call succeeds.  Any repair facilities opened
for $\mathcal S$ belong only to that candidate; the two candidates
may use the same elements of $F$. Return the cheapest
retained solution over all runs and profiles.

The four role sets of Section~\ref{sec:hard-main} now partition $U$. Each $t\in I$
may serve as a donor at its base location $i_t$. All oracle answers refer to the same fixed optimum as
in Algorithm~\ref{alg:Construct-Soft-Solution(SoCG)}. The analysis below uses its rounded radius profile.

\begin{algorithm}[h]
\caption{\textsc{Construct-Exchange-Solution}$(\mathcal R,r)$}\label{alg:Construct-Exchange-Solution(SoCG)}
\begin{algorithmic}[1]
\State $U\gets[k]\setminus I$, $A\gets\{i_t:t\in I\}$
\State $\Iac\gets U$, \quad
$\Ids,\Iex,\Idn\gets\emptyset$, \quad $Q\gets C$
\While{$\Iac\ne\emptyset$}
  \State Choose $\ell\in \Iac$ of minimum $r_\ell$
  \State $(i_\ell,D_\ell,a_\ell)\gets{}$ \Call{Find-Soft-Dense-Ball}{$\ell,Q,A,\mathcal R,r$}
  \State $A\gets A\cup\{i_\ell\}$; $\Iac\gets \Iac\setminus\{\ell\}$
  \If{$a_\ell\le r_\ell$}
    \State $\Ids\gets \Ids\cup\{\ell\}$
  \Else
    \State Query $N_\ell=\{t\in[k]:D_\ell\cap C_t^*\ne\emptyset\}$
       and $\min_{t\in N_\ell}r_t=a_\ell$
    \State $\Iex\gets \Iex\cup\{\ell\}$, \quad
           $\Idn\gets \Idn\cup(N_\ell\setminus I)$
    \State $\Iac\gets \Iac\setminus N_\ell$, \quad $Q\gets Q\setminus D_\ell$
  \EndIf
\EndWhile
\State  Select one unused facility for each $t\in \Idn$, adding it to $A$, as in Section~\ref{subsec:Donor-Locations-and-Feasibility}
\For{each $\theta\in\Theta$ from \eqref{eq:hard-threshold-set} of Section~\ref{sec:hard-main}}
  \State Test the radii of Section~\ref{subsec:Donor-Locations-and-Feasibility} by the maximum-flow,  using the facility set $A$ with the original capacities $(u_i)_{i\in A}$
  \State Retain the assignment if the integral flow serves all clients
\EndFor
\State \Return the cheapest retained solution by actual service radii
\end{algorithmic}
\end{algorithm}

With oracle answers, whenever $D_\ell$ is removed, every active label whose cluster meets $D_\ell$ becomes a donor.  Thus every remaining active
cluster $C_h^*$ stays in $Q$. Also, $r_t\ge a_\ell>r_\ell$ for every $t\in N_\ell$,
so no previously processed direct-service or exchangeable label can
belong to $N_\ell$. Thus the donor set has the required properties. At termination,
$N_\ell\subseteq I\cup \Idn$ for every $\ell\in \Iex$,
and the corresponding sets $D_\ell$ are pairwise disjoint.

\subsection{A Modified Dense-Ball Search}
Algorithm~\ref{alg:Find-Soft-Dense-Ball(SoCG)} takes the current open set
$A$ as an additional argument and maximizes the score of
Section~\ref{sec:hard-dense} over $F\setminus A$. Since $|A|<k$ at each
call, an unused copy of every input facility is available, so the
maximum score is unchanged by this restriction.
 It uses the same
anchor and containment queries as Algorithm~\ref{alg:find-candidate-dense-ball}. If containment holds and $a>r_\ell$, query the oracle whether
there exists $t\in I$ satisfying
\begin{align*}
    D\cap C_t^*\ne\emptyset
\qquad\text{and}\qquad
C_\ell^*\nsubseteq\ball_C(p_t,2r_t+2r_\ell).
\end{align*}
If no such label exists, accept the ball; otherwise, query a witnessing
label $t$.

\begin{algorithm}[h]
    \caption{\textsc{Find-Soft-Dense-Ball}$(\ell,Q,A,\mathcal R,r)$}\label{alg:Find-Soft-Dense-Ball(SoCG)}
    \begin{algorithmic}[1]
        \State $Q'\gets Q$
\For{$v=1,\ldots,k$}
  \State  Choose $y\in F\setminus A$ maximizing $\min\{u_y,|Q'\cap\ball_C(y,r_\ell)|\}$
  \State $D\gets Q'\cap\ball_C(y,r_\ell)$
 \State Query the oracle for $a=\min\{r_h : h\in[k],\ D\cap C_h^*\neq\emptyset\}$
  \State  Query the oracle whether $C_\ell^*\subseteq \ball_C(y,3r_\ell+2a)$
  \If{no}
    \State $Q'\gets Q'\setminus\ball_C(y,r_\ell+2a)$
  \ElsIf{$a\le r_\ell$}
    \State $i_\ell\gets y$, $D_\ell\gets D$, $a_\ell\gets a$;~ \Return $(i_\ell,D_\ell,a_\ell)$
  \Else
    \State Query the oracle whether there exists $t\in I$ such that
$D\cap C_t^*\ne\emptyset$ and
$C_\ell^*\nsubseteq\operatorname{ball}_C(p_t,2r_t+2r_\ell)$
\If {no}\quad \State $i_\ell\gets y$, $D_\ell\gets D$, $a_\ell\gets a$; ~\Return $(i_\ell,D_\ell,a_\ell)$
 \EndIf
\State Query the oracle for a witnessing label $t$
    \State $Q'\gets Q'\setminus\ball_C(p_t,2r_t)$
  \EndIf
\EndFor

    \end{algorithmic}
\end{algorithm}

Suppose $\mathcal R$ is consistent and $C_\ell^*\subseteq Q$. With oracle answers, Algorithm~\ref{alg:Find-Soft-Dense-Ball(SoCG)} accepts within $k$ trials.
 While $C_\ell^*\subseteq Q'$, an unused copy of the input facility
underlying $i_\ell^*$ has score at least $|C_\ell^*|$, so $\min\{u_y,|D|\}\ge |C_\ell^*|$.
The first deletion preserves $C_\ell^*$ and removes the remaining
clients of the anchor cluster by Lemma~\ref{lem:alg-1-property}. For the second deletion,
$p_t\in C_t^*$ implies $C_t^*\subseteq\ball_C(p_t,2r_t)$.
If this ball contained $x\in C_\ell^*$, every $j\in C_\ell^*$ would
satisfy $d(p_t,j)\le d(p_t,x)+d(x,j)\le2r_t+2r_\ell$, contradicting
the choice of $t$. Each rejection therefore preserves $C_\ell^*$ and
eliminates a different non-target cluster meeting $D$. There are at
most $k-1$ rejections. The accepted triple satisfies the capacity,
density, and containment bounds of Lemma~\ref{lem:alg-1-property} and, when $a_\ell>r_\ell$,
also satisfies
\begin{align*}
C_\ell^*\subseteq\ball_C(p_t,2r_t+2r_\ell)
\qquad(t\in N_\ell\cap I).
\end{align*}

\subsection{Donor Locations and Feasibility}\label{subsec:Donor-Locations-and-Feasibility}

For $t\in I\cup \Idn$, we use the sets $\Gamma_t=\{\ell\in \Iex:t\in N_\ell\}$ above.
Process the labels $t\in\Idn$ in any order. For each label, choose
\[
 i_t\in\arg\max_{i\in V_t\setminus A}u_i,
 \qquad V_t=\bigcap_{\ell\in\Gamma_t}\ball_F(i_\ell,r_\ell+r_t),
\]
and add $i_t$ to $A$. With oracle answers, a client in
$D_\ell\cap C_t^*$ certifies $d(i_\ell,i_t^*)\le r_\ell+r_t$ for
every $\ell\in\Gamma_t$, so $i_t^*\in V_t$. Since fewer than $k$
facilities have been selected before this step, an unused copy of
the input facility underlying $i_t^*$ belongs to $V_t\setminus A$.
Thus $u_{i_t}\ge u_{i_t^*}\ge |C_t^*|$. For $t\in I$,  Algorithm~\ref{alg:Construct-Soft-Solution(SoCG)} and consistency give
$u_{i_t}\ge |C_t^*|$ and $d(i_t,p_t)\le r_t$.

Use the exchange set $E(\theta)$ and, for all labels in $U$, the radii
in \eqref{eq:hard-output-radii} of Section~\ref{sec:hard-main}. For each $t\in I$, set
\begin{align*}
q_t(\theta)&=\max\bigl(\{r_\ell:\ell\in E(\theta)\cap\Gamma_t\}\cup\{0\}\bigr),\quad
R_t(\theta)=3r_t+2q_t(\theta).
\end{align*}

If $U=\emptyset$, \eqref{eq:hard-threshold-set} gives $\Theta=\{0\}$ and the flow uses just the
base balls of radii $3r_t$.

\begin{lemma}\label{lem:Feasibility of the exchanges}
    For a consistent state and oracle answers, every $\theta\in[0,1]$
admits an assignment within the radii $R_h(\theta)$ that respects
 the original capacities and opens the set $A\subseteq F$ with $|A|\le k$.
\end{lemma}

\begin{proof}
Apply the exchanges of Lemma~\ref{lem:output-radii} with donors in $I\cup \Idn$.
Each $\ell\in E(\theta)$ takes $|C_\ell^*|$ clients from $D_\ell$ and,
for each donor $t$, sends back as many clients of $C_\ell^*$ as it
took from $C_t^*$. The $D_\ell$ are pairwise disjoint and contain
only donor clients for $\ell\in E(\theta)$. Thus every client is
assigned once and every donor retains load $|C_t^*|$. Lemma~\ref{lem:output-radii} gives
the radius bounds for labels in $U$.

For $t\in I$, every retained client lies in its base ball of radius
$3r_t$. A client $j$ received from $\ell\in E(\theta)\cap\Gamma_t$
satisfies, by the acceptance condition in Algorithm~\ref{alg:Find-Soft-Dense-Ball(SoCG)},
\begin{align*}
d(i_t,j)
&\le d(i_t,p_t)+d(p_t,j)
 \le r_t+(2r_t+2r_\ell)\le R_t(\theta).
\end{align*}
 The selected facilities $i_h$, one per label $h\in[k]$, are distinct
elements of $F$, even when their locations coincide. Thus the solution
opens the set $A=\{i_h:h\in[k]\}$.
\end{proof}

\subsection{Approximation Guarantee and Oracle Elimination}

\begin{lemma}\label{lem:Cost of the exchange completion}
For a consistent state and oracle answers, Algorithm~\ref{alg:Construct-Exchange-Solution(SoCG)} returns a
solution $\mathcal S'$ satisfying, for every $0<\tau\le1/\sqrt 2$,
\begin{align*}
\operatorname{cost}(\mathcal S')
 &\le (3+g(\tau))B_I+(3+2/\tau)B_U,
&
g(\tau)&=2\bigl[(1+1/\tau)\ln(1+\tau)-1\bigr].
\end{align*}
  \end{lemma}
\begin{proof}
For the analysis, let $\theta$ have distribution function
$F_\tau(x)=(1+1/\tau)x/(1+x)$ on $[0,\tau]$. Then
$2\mathbb E[\theta]=2\int_0^\tau(1-F_\tau(x))\,dx=g(\tau)$.
If $\ell$ exchanges with $t$, then $r_\ell<\theta a_\ell\le\theta r_t$.
Thus $q_t(\theta)\le\theta r_t$ and, for $t\in I$,
$\mathbb E[R_t(\theta)]\le(3+g(\tau))r_t$.

For $\ell\in \Iex$, write $x=r_\ell/a_\ell$.
If $x\le\tau$, direct service occurs exactly when $\theta\le x$, so
\begin{align*}
\mathbb E[R_\ell(\theta)]
 &=r_\ell+2(r_\ell+a_\ell)F_\tau(x)
 =(3+2/\tau)r_\ell .
\end{align*}
If $x>\tau$, direct service always occurs and
$3r_\ell+2a_\ell\le(3+2/\tau)r_\ell$.
For $t\in \Ids$, the radius is $5r_t\le(3+2/\tau)r_t$.
For $t\in \Idn$, each $\ell\in\Gamma_t$ has
$r_\ell<a_\ell\le r_t$, so $b_t=\min_{\ell\in\Gamma_t}r_\ell<r_t$.
By \eqref{eq:hard-output-radii} and $\tau\le1/\sqrt 2$,
\begin{align*}
R_t(\theta)
 &\le (3+\max\{2,4\tau\})r_t\le(3+2/\tau)r_t .
\end{align*}
Summing gives the claimed bound in expectation. The thresholds in \eqref{eq:hard-threshold-set}
realize every exchange set, and every radius depends on $\theta$ only
through that set. By Lemma~\ref{lem:Feasibility of the exchanges}, each passes the flow test. Thus the
cheapest retained assignment costs at most the expected sum of radii.
    \end{proof}

\paragraph{Combining the two candidates}
Fix a consistent terminal state of Algorithm~\ref{alg:Construct-Soft-Solution(SoCG)} and consider the execution of Algorithm~\ref{alg:Construct-Exchange-Solution(SoCG)} with oracle answers for the same optimum. Take $\tau=0.557$ and write
$\alpha=3+g(\tau)$, $\beta=3+2/\tau$.
By Lemmas~\ref{lem:soft-4-app-ratio(SoCG)} and~\ref{lem:Cost of the exchange completion} the two costs are bounded by
$4B_I+2B_U$ and $\alpha B_I+\beta B_U$ for the same $I$ and $U$.
Since $\alpha<4<\beta$, a convex combination gives
\begin{align*}
\min\{\operatorname{cost}(\mathcal S),\operatorname{cost}(\mathcal S')\}
 &\le \frac{\beta-\alpha}{2+\beta-\alpha}(4B_I+2B_U)
       +\frac{2}{2+\beta-\alpha}(\alpha B_I+\beta B_U)\\
 &=\xi(B_I+B_U).
\end{align*}
For this choice of $\tau$, we have
\begin{align*}
   \xi= \frac{4\beta-2\alpha}{2+\beta-\alpha}=3.7948629704\ldots<3.795.
\end{align*}

\paragraph{Eliminating the oracle}
Use the profile enumeration and representative sampling of Section~\ref{subsec:Approximation Guarantee and Oracle Elimination}.
For each successful run, branch over the oracle answers in Algorithm~\ref{alg:Construct-Exchange-Solution(SoCG)}
and its subroutine. A dense-ball trial has at most $k$ anchor labels,
two containment answers, and at most $|I|+1$ joint outcomes of the additional
existence and witness queries. A donor set has at most $2^k$ choices. Use the oracle and branching convention of Section~\ref{sec:prelim}
and a fixed tie order for facility choices. This enumeration includes the branch matching the fixed optimum.
Algorithm~\ref{alg:Construct-Exchange-Solution(SoCG)} retains only assignments that pass the integral flow test
at the original capacities.

There are at most $k^2$ dense-ball trials and $k$ donor-set queries per
branch, followed by at most $k+1$ flow tests. Thus one exchange completion
takes $[2k(k+1)]^{k^2}2^{k^2}n^{O(1)}$ time. Including the profiles and
repetitions of Section~\ref{subsec:Approximation Guarantee and Oracle Elimination}, the total time is
$2^{O(k^2\log(k+1)+k\log(2k/\epsilon))}n^{O(1)}$.

For the correct profile, Section~\ref{subsec:Approximation Guarantee and Oracle Elimination} yields a successful run with a consistent terminal state with probability at least $1-n^{-2}$. The enumeration for that state includes a branch of Algorithm~\ref{alg:Construct-Exchange-Solution(SoCG)} that agrees with the fixed optimum, so both candidates enter the comparison. Since  the radius profile is enumerated with precision $\epsilon/4$, Lemma~\ref{lem:guess-radii} gives
$B_I+B_U\le(1+\epsilon/4)\opt$, the returned solution
satisfies, on this event,
\begin{align*}
\operatorname{cost}(\mathcal S_{\mathrm{out}})
 &\le\xi(1+\epsilon/4)\opt
 \le(3.795+\epsilon)\opt.
\end{align*}
This proves Theorem~\ref{thm:soft}.

\paragraph{AI Statement} We used ChatGPT-5.6 and ChatGPT-6.2 to assist with deriving and polishing various detailed arguments in the paper. The authors have verified the correctness and originality of all content, including references.   
     \bibliographystyle{plain}
    \bibliography{refs}
    % The old appendix.tex remains inactive: it contains unrelated legacy proofs.
    \clearpage
    \appendix
    
\section{Gap-Independent Set on Regular Graphs}\label{app:regular-gap}
We prove the two hardness statements used in Section~\ref{sec:hardness}. The
regularization below preserves the gap, rather than only the answer to
an exact decision problem.

\begin{lemma}\label{lem:gap-regularization}
For every fixed $c>1$, there is a deterministic polynomial-time
reduction from the promise problem
$\omega(H)\ge p_0$ versus $\omega(H)<p_0/c$ on simple graphs to
Regular Gap-Independent Set, where $p_0$ is a positive integer.  Its output threshold satisfies
$p\le\max\{3p_0,\lceil c\rceil+1\}$.
\end{lemma}
\begin{proof}
If $V(H)=\emptyset$ is empty or $p_0>|V(H)|$, the input cannot be a YES-instance.
Map it to $(K_s,s)$, where $s=\lceil c\rceil+1$.
This is a valid regular NO-instance, since $s\ge3$ and
$\alpha(K_s)=1<s/c$.
Hence assume $H$ is nonempty and $1\le p_0\le |V(H)|$.

First form $J$ by taking three disjoint copies of $H$ and adding
all edges between different copies. Then
\[
\omega(J)=3\omega(H)\ge3.
\]
Let $N=|V(J)|$ and let $D$ be its maximum degree; in particular $D\ge2$.
Take $D$ disjoint copies of $J$. For each $v\in V(J)$, introduce
$D-\deg_J(v)$ additional vertices, each adjacent precisely to the
$D$ copies of $v$. No two additional vertices are adjacent.
Call the resulting graph $J'$.

Every copied vertex has degree $\deg_J(v)+(D-\deg_J(v))=D$,
and every additional vertex has degree $D$. Thus $J'$ is regular.
The neighborhood of every additional vertex is independent, since
it consists of copies of one vertex in different, mutually disconnected
copies of $J$. A clique containing an additional vertex therefore has
size at most two. A clique using only copied vertices lies in one copy
of $J$. It follows that
\[
\omega(J')=\omega(J)=3\omega(H).
\]
There are at most $2DN=O(N^2)$ vertices, so the construction is polynomial.

Output $G=\overline{J'}$ and $p=3p_0$.
If $N'=|V(J')|$, then $G$ is $(N'-1-D)$-regular.
Since $N'\ge DN$, $N\ge3$, and $D\ge2$, its degree is positive.
Also $p\le N\le N'$ and
\[
\alpha(G)=\omega(J')=3\omega(H).
\]
Therefore both promise cases and the factor $c$ are preserved exactly,
and the threshold is multiplied by only three.
\end{proof}

\begin{proof}[Proof of Theorem~\ref{thm:regular-gap-np}]
The deterministic clique gap reduction underlying
Zuckerman's result~\cite{Zuckerman07} implies that, for every fixed
$c>1$, distinguishing $\omega(H)\ge p_0$ from $\omega(H)<p_0/c$
is NP-hard under deterministic polynomial-time reductions.
If necessary, use a larger constant gap to obtain the strict inequality
in the NO-case. Composing this reduction with
Lemma~\ref{lem:gap-regularization} gives the claimed NP-hardness on
regular graphs. A deterministic polynomial-time distinguisher would
therefore imply $P=NP$.
\end{proof}

\begin{proof}[Proof of Theorem~\ref{thm:regular-gap-fpt}]
Lin~\cite{Lin21} proves that, for every fixed $c>1$, distinguishing
$\omega(H)\ge p_0$ from $\omega(H)<p_0/c$ is
$\mathrm{W[1]}$-hard parameterized by $p_0$, under deterministic FPT
reductions. Apply Lemma~\ref{lem:gap-regularization}.
The additional transformation is polynomial-time, and its output
threshold is bounded by $\max\{3p_0,\lceil c\rceil+1\}$.
Since $c$ is fixed, this is an FPT reduction with parameter depending
only on $p_0$. The stated parameterized hardness and the exclusion of
$f(p)|V|^{O(1)}$-time deterministic algorithms follow.
\end{proof}

Stronger gaps are known, but the distinction between general and regular
graphs matters. For general graphs, Zuckerman~\cite{Zuckerman07} gives
NP-hardness for a gap of $n^{1-\delta}$ for every fixed $0<\delta<1$.
For regular graphs, the clique hardness of Brandes, Holm, and
Karrenbauer~\cite{BrandesHK16}, followed by complementation, gives
NP-hardness for a gap of $n^{1/2-\delta}$ for every fixed
$0<\delta<1/2$, where $n$ is the number of vertices.
On the parameterized side, Karthik C.~S. and Khot~\cite{KarthikK22}
prove $\mathrm{W[1]}$-hardness for distinguishing a clique of size $p$
from graphs with clique number less than $p/p^{1/H(p)}$, for any
unbounded nondecreasing computable function $H:\mathbb N\to\mathbb N$
with $H(p)\le p$. This stronger result uses randomized reductions.
Complementation gives the same gap for general Independent Set;
the regularization in Appendix~\ref{app:regular-gap} preserves the
ratio while multiplying the threshold by three. Our reduction needs
only the arbitrary constant gaps under deterministic reductions stated
in Theorems~\ref{thm:regular-gap-np} and~\ref{thm:regular-gap-fpt}.

\section{Extension to Outliers}\label{app:outliers}

We extend the deterministic $(5+\epsilon)$-approximation of Section~\ref{sec:hard}
to  hard capacities with an outlier budget $z$, where $0\leq z\leq |C|$. A dense set
may now contain clients left unassigned by the optimum. Whenever an
exchange serves one such client, it can leave one client of the
exchanging cluster unassigned in its place.

If $z=|C|$, return the empty solution. Otherwise, enumerate the number
$k\ge 1$ of nonempty clusters as in Section~\ref{sec:prelim}.  For each label count, include the all-zero radius vector and the vectors obtained from Lemma~\ref{lem:guess-radii}. Run the construction below for each enumerated vector, and return the cheapest feasible solution over all runs.
  For the analysis, fix an optimum
with nonempty clusters $C_1^*,\ldots,C_k^*$ and outlier set $O^*$, so that $C=O^*\mathbin{\dot\cup}C_1^*\mathbin{\dot\cup}\cdots
\mathbin{\dot\cup}C_k^*$ and $|O^*|\le z$. All oracle answers refer to
this optimum.  We use the definition of safety
and the fixed facility ordering from Section~\ref{sec:hard}.

\subsection{Finding a Dense Ball with Outliers}\label{app:outlier-search}
The procedure \textsc{Find-Outliers-Dense-Ball}
(Algorithm~\ref{alg:outlier-dense-ball}) modifies Algorithm~\ref{alg:find-candidate-dense-ball} only by
accepting immediately when its dense set consists entirely of optimal
outliers. The symbol $\bot$ records this case.

\begin{lemma}\label{lem:outlier-dense}
Under the hypotheses of Lemma~\ref{lem:alg-1-property}, Algorithm~\ref{alg:outlier-dense-ball},
with oracle answers, returns within $k$ trials either a triple satisfying
all conclusions of Lemma~\ref{lem:alg-1-property} or $(i_\ell,D_\ell,\bot)$, where
$i_\ell\in U$ is safe for $\ell$,
\begin{align*}
    D_\ell\subseteq Q\cap\ball_C(i_\ell,r_\ell)\cap O^*,
\qquad
\min\{u_{i_\ell},|D_\ell|\}\ge |C_\ell^*|.
\end{align*}
\end{lemma}
\begin{proof}
The score bound follows from Lemma~\ref{lem:alg-1-property}. The new branch accepts
immediately, so every rejected trial has an ordinary anchor.
The rejection and termination arguments of Lemma~\ref{lem:alg-1-property} apply unchanged.
\end{proof}

\begin{algorithm}[H]
\caption{\textsc{Find-Outliers-Dense-Ball}$(\ell,Q,U)$}
\label{alg:outlier-dense-ball}
\begin{algorithmic}[1]
\State $Q'\gets Q$
\For{$v=1,\ldots,k$}
  \State Query the oracle for a facility $y\in U$ maximizing
         $\min\{u_i,|Q'\cap\ball_C(i,r_\ell)|\}$
         among facilities safe for $\ell$;\quad $D\gets Q'\cap\ball_C(y,r_\ell)$
  \State Query the oracle whether $D\subseteq O^*$
  \If{yes}
    ~ $i_\ell\gets y$, $D_\ell\gets D$, $a_\ell\gets\bot$;~\Return $(i_\ell,D_\ell,a_\ell)$
\EndIf
 \State Query the oracle for
         $a=\min\{r_h:h\in[k],\ D\cap C_h^*\ne\emptyset\}$
\State Query the oracle whether
$C_\ell^*\subseteq\ball_C(y,3r_\ell+2a)$;
\If{yes}~$i_\ell\gets y$, $D_\ell\gets D$, $a_\ell\gets a$; ~\Return $(i_\ell,D_\ell,a_\ell)$
  \EndIf
  \State $Q'\gets Q'\setminus\ball_C(y,r_\ell+2a)$
\EndFor

\end{algorithmic}
\end{algorithm}

\subsection{The Main Procedure}
\label{sec:outlier-main}
In addition to the four label sets of Section~\ref{sec:hard-main}, we maintain a set $P$ of labels whose accepted dense sets consist entirely of optimal outliers.
The modified search returns $(i_\ell,D_\ell,\bot)$ in this case, the algorithm adds $\ell$ to $P$, removes $D_\ell$ from the search set $Q$, and a label $\ell\in P$
always uses radius $r_\ell$. Otherwise, the usual triple $(i_\ell,D_\ell,a_\ell)$ is used, and we use the radii in \eqref{eq:hard-output-radii}
and the thresholds in \eqref{eq:hard-threshold-set} of Section~\ref{sec:hard-main}.

After selecting the donor facilities, the algorithm tests each
threshold in \eqref{eq:hard-threshold-set}. It computes an integral maximum flow on the full
client set $C$ using the original capacities and retains the
assignment if the flow value is at least $|C|-z$. The unassigned
clients form the outlier set.

With oracle answers, the main procedure \textsc{Construct-Outlier-Solution} (Algorithm \ref{alg:outlier-solution}) returns a feasible solution with at most $z$ outliers.

\begin{algorithm}[htbp]
\caption{\textsc{Construct-Outlier-Solution}}\label{alg:outlier-solution}
\begin{algorithmic}[1]
\State Initialize the profile, label sets, $Q$, and unused facilities $U$
       as in Algorithm~\ref{alg:classify-active-index}
\State $P\gets\emptyset$
\While{$\Iac\ne\emptyset$}
  \State Choose $\ell\in \Iac$ of minimum $r_\ell$
  \State $(i_\ell,D_\ell,a_\ell)\gets{}$
         \Call{Find-Outliers-Dense-Ball}{$\ell,Q,U$}
  \State $U\gets U\setminus\{i_\ell\}$, \quad
         $\Iac\gets \Iac\setminus\{\ell\}$
  \If{$a_\ell=\bot$}
    \State $P\gets P\cup\{\ell\}$, \quad $N_\ell\gets\emptyset$,
           \quad $Q\gets Q\setminus D_\ell$
  \Else
    \State Apply the direct-service or exchangeable-label update
           in lines \ref{algstep:direct-service}--\ref{algstep:Fac-Q} of Algorithm~\ref{alg:classify-active-index}
  \EndIf
\EndWhile
\State Select donor facilities by Algorithm~\ref{alg:select-donor} and form $\Theta$ as in \eqref{eq:hard-threshold-set}
\For{each $\theta\in\Theta$}
  \State Compute an integral maximum flow on all of $C$ in the network
         of the maximum-flow with radii $R_h(\theta)$ and capacities $u_{i_h}$
  \If{the flow value is at least $|C|-z$}
    \State Retain its assignment and take the unassigned clients
           as its outlier set
  \EndIf
\EndFor
\State \Return a minimum-cost solution in $\mathcal S$, measured by its actual service radii
\end{algorithmic}
\end{algorithm}
Lemma~\ref{lem:hard-loop-invariants} extends by adding $P$ to the label partition and the set of
selected labels, and replacing $I_{\mathrm{ex}}$ by
$P\cup I_{\mathrm{ex}}$ in the formula for $Q$ and the disjointness claim.
Indeed, a new $P$-label deletes only optimal outliers. Earlier labels
in $P$ cannot become donors, by the same radius-order argument as in
Lemma~\ref{lem:hard-loop-invariants}. All other steps of that proof are unchanged. In particular,
the dense sets indexed by $P\cup I_{\mathrm{ex}}$ are pairwise disjoint,
$D_\ell\subseteq O^*$ for $\ell\in P$, and
\begin{align*}
    D_\ell\subseteq O^*\cup\bigcup_{t\in N_\ell}C_t^*,
\qquad N_\ell\subseteq I_{\mathrm{dn}}
\quad(\ell\in I_{\mathrm{ex}}).
\end{align*}

\subsection{Selecting Donor Facilities}\label{subsec:Feasibility of the Exchanges}
Algorithm~\ref{alg:select-donor} and its proof in Section~\ref{sec:hard-donors} apply unchanged, using the
extended invariants above. It remains to account for optimal outliers
in the exchange construction.

\paragraph{Feasibility of the completed solution}
With oracle answers, the selected facilities can serve at least $|C|-z$ clients for every $\theta\in[0,1]$. To prove this, fix $\theta$ and let $W=P\cup E(\theta)$, where $E(\theta)$ is the exchange set of Section~\ref{sec:hard-main}. For each $\ell\in W$, choose $Q_\ell\subseteq D_\ell$ of
size $|C_\ell^*|$ and pair its clients bijectively with those of $C_\ell^*$
via  $\pi_\ell:Q_\ell\to C_\ell^*$.
The search invariant gives
$\min\{|D_\ell|,u_{i_\ell}\}\ge |C_\ell^*|$, so $i_\ell$ can serve
all of $Q_\ell$ within radius $r_\ell$.

For each pair $x\in Q_\ell$ and $y=\pi_\ell(x)\in C_\ell^*$, assign
$x$ to $i_\ell$. The original status of $x$ determines where $y$ goes.
\begin{itemize}
    \item  If $x\in C_t^*$, then $t\in N_\ell\subseteq \Idn$.
      Assign $y$ to $i_t$ in place of $x$. Donor $t$ thus receives one
      client for each client it gives up.
      \item If $x\in O^*$, leave $y$ unassigned. The exchange serves the
      former outlier $x$, and $y$ becomes an outlier in its place.
\end{itemize}
Both rules may apply to different pairs from the same $Q_\ell$. If
$\ell\in P$, only the second rule applies, so all of $C_\ell^*$ becomes
unassigned. Unpaired clients retain their original label or outlier status,
with each retained label $t$ served by $i_t$.

These exchanges can be made simultaneously.
The sets $Q_\ell$ are disjoint and contain only donor clients and
optimal outliers. Their images are distinct optimal clusters with labels
in $W$, disjoint from the donors and $O^*$. The exchanges therefore
assign each served client exactly once. Each donor sends and receives
the same number of clients, so its load remains $|C_t^*|\le u_{i_t}$.
Let $X_\ell=Q_\ell\cap O^*$. The resulting outlier set is
\begin{align*}
O=\left(O^*\setminus\bigcup_{\ell\in W}X_\ell\right)
  \cup\bigcup_{\ell\in W}\pi_\ell(X_\ell).
\end{align*}
The sets removed from $O^*$ are disjoint, and each is replaced by a
disjoint set of equal size outside $O^*$. Hence $|O|=|O^*|\le z$.

A label in $P$ exchanges exclusively with $O^*$. Every client received
by a donor therefore comes from an ordinary exchange in $E(\theta)$,
to which the radius bound of Lemma~\ref{lem:output-radii} applies. The same lemma covers
retained donor clients and direct service. The chosen facilities are
distinct by the updates to $U$, and their number is $k$.
This assignment witnesses a flow of value at least $|C|-z$ for every
threshold. The algorithm recovers a feasible assignment by computing an integral maximum flow.

\subsection{Approximation Guarantee and Oracle Elimination}
With oracle answers, each ordinary label $h$ satisfies $\mathbb{E}_\theta[R_h(\theta)]\le 5r_h$ for the uniform threshold used in the proof of Lemma~\ref{lem:threshold}. For $h\in P$, we have $R_h(\theta)=r_h$ for every threshold. By Section~\ref{subsec:Feasibility of the Exchanges}, every threshold passes the flow test. Since \eqref{eq:hard-threshold-set} realizes every exchange set, the returned cost satisfies
\begin{align*}
\operatorname{cost}(\mathcal S)
&\le \min_{\theta\in\Theta}\sum_{h=1}^kR_h(\theta)
 \le \mathbb E_\theta\!\left[\sum_{h=1}^kR_h(\theta)\right]\\
&\le 5\sum_{h\notin P}r_h+\sum_{h\in P}r_h
 \le (5+\epsilon)\opt,
\end{align*}
where the last inequality is the rounding bound of Section~\ref{sec:prelim} and  uses precision $\epsilon/5$. For the all-zero profile, $I_{\mathrm{ex}}=I_{\mathrm{dn}}=\emptyset$
and $\Theta=\{0\}$; the same feasibility proof gives a zero-cost
solution when $\opt=0$.

\paragraph{Eliminating the oracle}
Only the dense-ball branching changes from Appendix~\ref{app:hard-oracle}.
For each candidate facility, there is one $\bot$ branch and at most
$2k$ ordinary branches, consisting of an anchor radius and an
acceptance bit. The branching factor per trial is therefore at most
$k(2k+1)$. All remaining enumeration, termination, and verification
bounds are those of Appendix~\ref{app:hard-oracle}, giving the same  running
time and a deterministic $(5+\epsilon)$-approximation.
This proves Theorem~\ref{thm:hard-outliers}.
\end{document}